\documentclass[aps,prd,twocolumn,showpacs,superscriptaddress,nofootinbib,preprintnumbers]{revtex4-2}
\usepackage[utf8]{inputenc}
\usepackage{style}

\begin{document}
\preprint{SISSA 28/2026/FISI}

\title{Multi-messenger probes of heavy dark matter in intermediate-mass black hole spikes}

\author{Roberto Caiozzo\orcidlink{0009-0001-3061-4463}}
\email{rcaiozzo@sissa.it}
\affiliation{SISSA, International School for Advanced Studies, via Bonomea 265, 34136, Trieste, Italy}
\affiliation{INFN, Sezione di Trieste, via Valerio 2, 34127 Trieste, Italy}

\author{Takuya Okawa\orcidlink{0009-0003-9478-380X}}
\email{tokawa@sissa.it}
\affiliation{SISSA, International School for Advanced Studies, via Bonomea 265, 34136, Trieste, Italy}
\affiliation{INFN, Sezione di Trieste, via Valerio 2, 34127 Trieste, Italy}
\affiliation{IFPU - Institute for Fundamental Physics of the Universe, Via Beirut 2, 34014 Trieste, Italy}

\author{Piero Ullio\orcidlink{0000-0003-1979-1079}}
\email{ullio@sissa.it}
\affiliation{SISSA, International School for Advanced Studies, via Bonomea 265, 34136, Trieste, Italy}
\affiliation{INFN, Sezione di Trieste, via Valerio 2, 34127 Trieste, Italy}
\affiliation{IFPU - Institute for Fundamental Physics of the Universe, Via Beirut 2, 34014 Trieste, Italy}

\date{\today}

\begin{abstract}
Intermediate mass black holes (IMBHs) wandering in the Galactic halo could be surrounded by dense dark matter (DM) spikes, providing very bright sources of DM annihilation products. Such spikes are particularly promising targets for indirect searches for super heavy DM, since annihilation-induced depletion of their innermost regions can lead to a milder suppression of the signal with increasing DM mass than for conventional targets. We investigate the prospects for detecting gamma-ray and neutrino point sources associated with a Galactic population of IMBHs, modeled using a mock catalogue of Milky Way analogues from the EAGLE simulations, estimating the projected sensitivities of LHAASO and IceCube. Within the adopted population scenario, annihilation cross sections as small as $\mathcal{O}(10^{-32})\,{\rm cm}^3\,{\rm s}^{-1}$ can be probed for PeV-scale DM, well below the characteristic partial-wave unitarity benchmark. Gamma-ray searches generally provide the largest reach, while neutrino observations offer complementary sensitivity, particularly to leptonic final states. We discuss the robustness of these results against uncertainties in spike formation and compare them with searches targeting spikes around supermassive black holes. Our findings motivate dedicated multi-messenger searches for this population of exotic sources, opening a new window onto super heavy DM.
\end{abstract}

\maketitle

\section{Introduction}
\label{sec:introduction}

The formation of a massive black hole at the center of a dark matter (DM) halo may leave a dramatic imprint on the DM density profile within the black hole's sphere of influence. Applying a formalism originally developed to study the response of a collisionless stellar ensemble~\cite{1995ApJ...440..554Q}, Gondolo and Silk~\cite{Gondolo:1999ef} showed that, in the adiabatic limit, the growth of the black hole induces a pile-up of cold states trapped deeper and deeper in the growing potential well, turning the initial cusp predicted in N-body simulations of collisionless DM into a much denser ``spike''. The environments around central black holes may then actually be the regions with the highest density of DM in the late Universe, with a number of potentially observable effects.

If the structure of the spike survives eventual external perturbations from other components in the environment~\cite{Karydas:2026ctq, herrera2026,Sharpe:2026nqq}, and does not experience major mergers with black holes of comparable mass~\cite{Merritt:2002vj,Kavanagh:2018}, and irrespective of the particle nature of DM, as long as it does not significantly reshape the (assumed) collisionless phase space distribution function, dressing a black hole with a dense spike has an impact on the orbital evolution of the inspiral of a compact object onto the black hole and the subsequent gravitational wave signal. Such an effect has been shown to be especially important and potentially detectable for Extreme Mass Ratio Inspirals (EMRIs), see, e.g.,~\cite{Eda:2013gg,Eda:2014kra,Macedo:2013qea,Barausse:2014tra,Karydas:2024fcn,Kavanagh:2024lgq}.
The extreme densities also make these environments natural playgrounds to test mild violations of the hypothesis that DM is strictly collisionless. Among the particle-physics properties discussed in this context are the DM self-interaction coupling, which reshapes the overdensity~\cite{Shapiro:2014oha,Shapiro:2018vju,Alonso-Alvarez:2024gdz,VMSabarish:2025tya,BetancourtKamenetskaia:2025ivl}; the scattering strength of DM with ordinary matter, in case of, e.g., sub-GeV particles forming a dense spike around the supermassive black hole in an active galactic nucleus~\cite{Wang:2021jic,Granelli:2022ysi,Cline:2022qld,Ferrer:2022kei,Herrera:2023nww,DeMarchi:2024riu,Jeesun:2025gzt}; and the DM pair-annihilation rate into ordinary matter, possibly depleting the spike in the innermost region and, at the same time, giving rise to bright indirect-detection signals.

Pair annihilation is the effect that has been most extensively studied in the literature. The focus has been mainly on supermassive black holes (SMBHs) and a putative spike around Sgr~A$^\star$ at the center of the Milky Way, deriving constraints on the annihilation cross section for a given DM mass and Standard Model annihilation final state, or on the parameter space of a given particle physics scenario, see, e.g.,~\cite{Gondolo:1999ef,Bertone:2002je,Gnedin:2003rj,Merritt:2002vj,Bertone:2005hw,Sandick:2016zeg,Balaji:2023hmy}. The derived limits are, in general, very tight, cutting sharply into the realm of Weakly Interacting Massive Particles (WIMPs) as DM candidates. At the same time, since they rely on a single target, Sgr~A$^\star$, these limits depend crucially on applying to this single case the set of assumptions that lead to the formation of the spike, as well as those governing its evolution and preventing its disruption until the present day~\cite{Ullio:2001fb,Merritt:2002vj,Bertone:2005hw,Merritt:2006mt,Goerdt:2008}.
Spikes around intermediate-mass black holes (IMBHs) have been proposed as an alternative target~\cite{Zhao:2005zr,Bertone:2005xz,Bertone:2009kj,Bringmann:2009ip,Aschersleben:2024xsb}. IMBHs are generically defined as black holes with masses between about $10^2$ and $10^6 M_\odot$. Their existence is predicted in hierarchical cold DM models of structure formation, and a significant number of them are expected to have conserved ``pristine'' configurations, i.e., most relevantly, to not have undergone mergers with other comparable-size black holes, and to reside in environments of low stellar density, where the dark matter relaxation time due to stellar scattering is much longer. Rather than relying on a single realization, formation and evolution arguments can be applied to IMBH spikes at a statistical level, leading to the prediction that several black holes dressed by non-disrupted spikes may be orbiting in the Milky Way halo, associated with (possibly dark) substructures that have accreted to form our Galaxy.

Spikes are particularly promising targets for indirect searches for heavy DM. At fixed annihilation cross section, the annihilation rate in a halo generally scales with the inverse of the square of the DM mass, reflecting the decrease in the DM number density. In spikes, however, DM pair annihilation can efficiently reshape the innermost region, depleting the DM density if this exceeds a maximum value, which, again at fixed annihilation cross section, is approximately linearly proportional to DM mass. Increasing the DM mass therefore has two competing effects: it reduces the particle number density but, at the same time, it raises the saturation density and shrinks the region of depletion. As a result, as the DM mass increases, the sensitivity of indirect searches targeting DM spikes can improve sharply relative to conventional halo searches. 

The interest in heavy DM candidates, with masses extending beyond the traditional few-GeV to few-TeV WIMP range, has grown considerably in recent years. This is driven both by the null results from conventional WIMP searches, e.g.~\cite{LZ:2024zvo,XENON:2023cxc,PandaX:2024qfu}, and by the recognition that several beyond-the-Standard-Model (BSM) scenarios and alternative production mechanisms can accommodate DM masses at the PeV scale and beyond. In parallel, multi-messenger astronomy has opened a new observational window onto the ultra-high-energy Universe, most relevantly for this study through LHAASO's exploration of the PeV gamma-ray sky~\cite{LHAASO:2023rpg} and IceCube's observations of ultra-high-energy neutrinos~\cite{IceCube:2013cdw}. In this context, we investigate how a Galactic population of IMBHs surrounded by dense spikes of ultra-heavy DM can provide a very promising target for these wide-field-of-view  observatories, enabling the exploration of large portions of parameter space otherwise inaccessible, placing stringent constraints on the overall framework, as well as opening new opportunities for discovery.

We use natural units, $\hbar = c = 1$, throughout this work unless otherwise stated.

\section{Super-heavy DM models and indirect detection signals}
\label{sec:particle_physics_framework}

The conventional heavy-mass benchmark for pair-annihilating DM has most often been the so-called unitarity limit introduced by Griest \& Kamionkowski~\cite{Griest:1989wd} and refined in more recent years, see, e.g.,~\cite{Smirnov:2019ngs}. The argument stems from saturating the 2-body annihilation rate of DM particles in the early Universe with the partial-wave limit from unitarity~\cite{Smirnov:2019ngs}:
\begin{align}
    (\sigma v_{\mathrm{rel}})_{\mathrm{ann}} \leq
    (\sigma v_{\mathrm{rel}})_{\mathrm{total}} = \sum_J (\sigma_J v_{\mathrm{rel}})\,, \nonumber \\ 
    \text{with} \quad \sigma_J \leq \frac{4\pi (2J + 1)}{m_{\mathrm{DM}}^2 v_{\mathrm{rel}}^2}\,, \qquad
    \label{eq:unitaritybound}
\end{align}
where the total cross section may contain a bound-state contribution in addition to the annihilation part.
The thermal relic density of the DM particle, $\Omega_{\mathrm{DM}}$, is approximately inversely proportional to the thermally averaged annihilation rate; hence, an upper bound on $\Omega_{\mathrm{DM}}$ translates into an upper limit on the DM mass $m_{\mathrm{DM}}$. Within the standard model of cosmology, the limit is in the approximate range 100--300~TeV, depending on the specific scenario, including the assumed dominant partial wave (e.g., S-wave annihilation with $J=0$), whether the rate saturates the relative-velocity dependence of the bound (e.g., the S-wave scaling $(\sigma v_{\mathrm{rel}}) \propto v_{\mathrm{rel}}^0$ in contact interactions, or long-range interaction Sommerfeld effects driving $(\sigma v_{\mathrm{rel}}) \propto v_{\mathrm{rel}}^{-1}$ at any temperature), and whether bound-state formation plays a prominent role, see, e.g.,~\cite{Bottaro:2021snn}.

There are, however, several viable scenarios in which the unitarity upper limit on the DM mass is relaxed or simply not applicable. In non-standard cosmologies prior to Big Bang nucleosynthesis, DM may initially be overproduced by an annihilation rate that is too small at freeze-out and later diluted to the currently observed density by entropy injection. This can happen in a generic scenario with an early phase of matter domination, before or during which DM freeze-out takes place, driven by a massive field that subsequently decays, see, e.g.,~\cite{Hamdan:2017psw,Bramante:2017obj}. It may also involve freeze-out in a hidden sector that is highly decoupled from the Standard Model visible sector and hence possibly has a different temperature. In this case, the relation between the DM annihilation cross section and the DM relic abundance could be significantly altered compared to the standard freeze-out result, and the hidden sector could also significantly reheat the visible sector after freeze-out, see, e.g.,~\cite{Berlin:2016vnh,Berlin:2016gtr,Cirelli:2018iax}. In scenarios of this kind, a consistent DM thermal relic abundance can be obtained for DM as heavy as, say, 1--100~PeV. Even more massive thermal DM is allowed in scenarios involving towers of states rather than a single 2-body process, see, e.g.,~\cite{Kim:2019udq,Kramer:2020sbb,Frumkin:2022ror}. Finally, one cannot refer to Eq.~(\ref{eq:unitaritybound}) as a strict upper limit on the DM pair-annihilation rate, since, as already pointed out in~\cite{Griest:1989wd}, if DM is not a point particle but a bound state of heavy constituents, summing the $J$ series up to the maximum allowed angular momentum gives the bound $\sigma \leq \sigma_\mathrm{max} \sim 4\pi R^2$, with $R$ being the ``size'' of the particle as related to some confinement scale. If $R$ is large, the annihilation cross section is large and the DM can be super-heavy, see, e.g.,~\cite{Harigaya:2016nlg,Geller:2018biy,Contino:2018crt}.

Our analysis will explore the detectability of annihilating DM at the PeV scale and beyond without referring to any of the specific scenarios discussed above. A model will be specified in terms of \textit{i)} the DM mass; \textit{ii)} the total annihilation rate in a dark matter halo today, assuming velocity-independent S-wave annihilation and neglecting possible long-range interaction or bound-state effects; and \textit{iii)} the dominant 2-body Standard Model particle final state. This phenomenological description can be readily applied to a subset of the super-heavy DM models in the literature, as well as used, at least approximately, to infer the reach or constraints in other scenarios. When showing results in the mass versus annihilation rate plane, we will use
\begin{equation}
    \left(\sigma_{J=0} v_{\mathrm{rel}}\right)_{\max } \simeq 1.5 \times 10^{-27} \mathrm{~cm}^3 / \mathrm{s}\left(\frac{1 \mathrm{PeV}}{m_{\mathrm{DM}}}\right)^2\left(\frac{0.1}{v_{\mathrm{rel}}}\right),
    \label{eq:un_bound}
\end{equation}
as a visual benchmark, while freely exploring the parameter space.

We will concentrate on gamma rays and neutrinos as messengers of DM annihilation. These signals are dominated by prompt emission at the sources. The expected differential $\gamma$-ray flux at Earth takes the form:
\begin{align}
    \frac{\mathrm{d}\Phi_\gamma}{\mathrm{d}E_\gamma} \simeq
    \dfrac{1}{8\pi}
    \dfrac{(\sigma v_\mathrm{rel})}{m_\mathrm{DM}^2}
    J_\mathrm{sp}
    \dfrac{\mathrm{d}N_\gamma^{\rm f}}{\mathrm{d}E_\gamma}
    e^{-\tau_{\gamma\gamma}}\,,
    \label{eq:gammaflux}
\end{align}
while, focusing on muon-flavor neutrinos, which maximize the angular resolution in high-energy neutrino detectors, the differential neutrino plus antineutrino flux at Earth is given by:
\begin{align}
    \frac{\dd\Phi_{\nu_\mu+\bar\nu_\mu}^{\oplus}}
         {\dd E_\nu}
    &=
    \frac{1}{8\pi}
    \frac{(\sigma v_\mathrm{rel})}{m_\mathrm{DM}^2}
    J_\mathrm{sp}
    \sum_{\alpha=e,\mu,\tau}
    P_{\alpha\mu}
    \frac{\dd N_{\nu_\alpha+\bar\nu_\alpha}^{\rm f}}
         {\dd E_\nu} \,.
    \label{eq:nu_spectrum_earth}
\end{align}
In these expressions, annihilation of self-conjugate DM particles has been assumed. The factor $J_\mathrm{sp}$ accounts for the line-of-sight integral towards the source of the squared DM density, as detailed further below, and ${\dd N_i^{\rm f}}/{\dd E_i}$ is the differential energy spectrum for species $i$ and a given SM final state $f$. The gamma-ray flux has been corrected for attenuation by high-energy photon absorption on background radiation fields during propagation; the optical depth $\tau_{\gamma\gamma}$ is discussed in detail in Appendix~\ref{sec:photon_attenuation}. The muon-neutrino flux accounts for neutrino oscillations, with oscillation phases completely averaged over propagation on Galactic scales. The corresponding probability for a neutrino produced with flavor $\alpha$ to be observed with flavor $\beta$ at Earth is given by
\begin{align}
    P_{\alpha\beta}
    &=
    \sum_i
    |U_{\alpha i}|^2
    |U_{\beta i}|^2\,,
    \label{eq:nu_osc_current}
\end{align}
where $U$ is the PMNS matrix, for which we use $\theta_{12}=33.4^\circ$, $\theta_{23}=49.0^\circ$, and $\theta_{13}=8.6^\circ$, and set the CP phase to zero~\cite{Esteban:2024eli,ParticleDataGroup:2024cfk}. Here the index $i$ runs over the neutrino mass eigenstates.

\begin{figure}[t]
\includegraphics{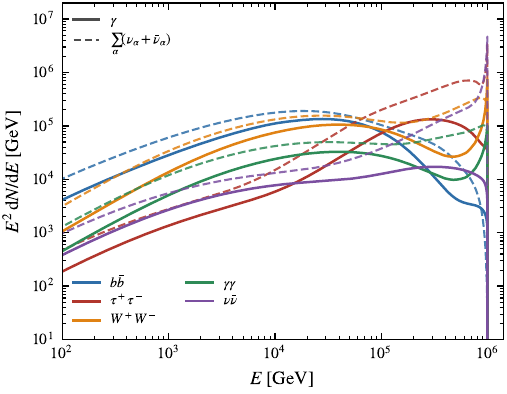}
  \caption{
  \justifying
  Prompt photon and $\nu$+$\bar\nu$ spectra summed over all the flavors calculated by HDMSpectra for DM with $m_\mathrm{DM} = 1~\mathrm{PeV}$ annihilating into $b\bar{b}$, $\tau^+\tau^-$, $W^+W^-$, $\gamma\gamma$, and $\nu\bar\nu$.}
  \label{fig:prompt_spectra}
\end{figure}

The estimation of DM annihilation yields requires a proper treatment of electroweak corrections. At an energy scale $Q$ far above the EW scale, radiative corrections can be enhanced logarithmically as a function of $Q^2/m_W^2$. Especially, soft and collinear emissions of gauge bosons are both logarithmically enhanced, leading to perturbative contributions of the form $[\alpha_i/(4\pi) \ln^2(Q^2/m_W^2)]^n$, while some other processes may be enhanced by a single logarithm or acquire no enhancement. Here, $\alpha_i \equiv g_i^2/(4\pi)$ is the fine-structure constant corresponding to the gauge coupling $g_i$. These logarithmically enhanced higher-order contributions can become relevant for $Q \gg m_W$, rendering fixed-order perturbative calculations inaccurate. We estimate photon and neutrino spectra using \texttt{HDMSpectra}~\cite{Bauer:2020jay}. It calculates the evolution of particle spectra above the EW scale by resumming these double-logarithmically enhanced radiative corrections to all orders. The corresponding particle spectra are matched to the broken-phase SM at the electroweak scale. Subsequent interactions, such as hadronization, showering, and decays, are estimated using \texttt{Pythia}~\cite{Bierlich:2022pfr}.

We consider the following annihilation channels:
\begin{align}
    \mathrm{DM~DM}
    &\to
    b\bar b,\quad
    \tau^+\tau^-,\quad
    W^+W^-,\quad
    \gamma\gamma,\quad
    \nu\bar\nu,
\end{align}
because these channels provide qualitatively different features in the resulting prompt spectra, as shown in Fig.~\ref{fig:prompt_spectra}: annihilation to $b\bar{b}$ predicts a broad and soft spectrum, while $\tau^+\tau^-$ is expected to yield a harder spectrum. The $W^+W^-$ channel gives an intermediate result, and the $\gamma\gamma$ channel leads to the hardest spectrum. For annihilation to $\gamma\gamma$ and $\nu\bar\nu$, we also include the contribution from the endpoint at $E_\gamma,\,E_\nu  = m_\mathrm{DM}$, although it is not shown in the plot. For the $\nu\bar\nu$ channel, we assume that DM particles annihilate into all flavors universally.
\section{IMBH spikes as DM point sources}
\label{sec:single_IMBH_sources}

Intermediate-mass black holes, with masses between $10^2$ and $10^6\,M_\odot$, can in principle form through a variety of theoretical mechanisms~\cite{Greene2020}, including runaway sequences of stellar mergers in dense stellar environments~\cite{Begelman:1978,Quinlan:1990,Lee:1993,Ebisuzaki:2001,PortegiesZwart:2002,Miller:2002}, direct collapse of atomically cooling gas clouds~\cite{Qin:2025ymc, Loeb:1994, Lodato:2006, Begelman:2006}, as remnants of massive Pop III stars~\cite{Bond1984,Madau2001,Karlsson2013}, or from primordial black holes~\cite{Hawking1971,Kawaguchi:2008}. The first conclusive detection of an IMBH occurred with the gravitational-wave event GW190521, which confirmed a remnant black hole mass of around $150\,M_\odot$~\cite{LIGO:2020}. Later, the event GW231123 revealed an even more extreme merger, consistent with two objects with masses $\gtrsim100\,M_\odot$ merging into an IMBH with a mass $\gtrsim200\,M_\odot$~\cite{LIGO:2025}. Current gravitational-wave detectors lose sensitivity to BH mergers with remnants above $\sim200\,M_\odot$~\cite{LIGOScientific:2021tfm}, so IMBHs of higher mass are currently outside the detectable window. In the future, the LISA mission will be sensitive to mergers above $\sim10^3\,M_\odot$, allowing the detection of GWs involving more massive IMBHs~\cite{AmaroSeoane:2017}. IMBHs have primarily been searched for through their dynamical effects on surrounding gas and stars and through accretion signatures, such as radio and X-ray emission. Although several globular clusters and low-mass galaxies have yielded IMBH candidates, no IMBH had been undisputedly confirmed~\cite{Greene2020} in the mass range between $250$ and $10^6\,M_\odot$. A particularly strong candidate is the one in the globular cluster $\omega$ Centauri, which contains seven unusually fast-moving stars in its central region, with motions consistent with a central black hole with a mass $\gtrsim8.2\times10^3\,M_\odot$~\cite{H_berle_2024}.

As already mentioned, the adiabatic growth -- i.e., on a timescale much longer than the orbital times of DM particles -- of a BH at the center of a DM halo induces the formation of a very dense DM spike~\cite{Gondolo:1999ef}. Much shallower enhancements are expected if a BH forms off-center or if its growth proceeds through non-adiabatic changes in the potential~\cite{Ullio:2001fb,Goerdt:2008}; however, most often phases of adiabatic accretion are expected after the system has dynamically relaxed, erasing earlier imprints and leading to a DM spike~\cite{Bertone:2024wbn,Caiozzo:2025mye}. The survival of spikes through merger events and perturbations by smaller objects has been much debated in the literature; see, e.g., most recently~\cite{herrera2026,Karydas:2026ctq}. There is consensus that major mergers, involving the inspiral of a compact object of comparable mass onto the BH, would significantly deplete the spike through 3-body scattering of DM particles~\cite{Merritt:2002vj,Kavanagh:2018}, while other environmental or evolutionary effects may be (much) less relevant.

With DM spike profiles potentially depending on BH formation, as well as on the DM halo's history and environment, the focus here is not on a single target, such as a possible spike surrounding Sgr~A$^\star$ at the Galactic center, but rather on a statistical ensemble. We target DM spikes associated with IMBHs that may have formed in progenitor halos at high redshift. Following the merger-tree process within the standard picture of hierarchical structure formation, such progenitors form larger systems, eventually reaching the size of Milky Way halos. During halo mergers, some black holes are expected to merge as well, forming a central supermassive BH, while others would remain unmerged, wandering through the DM halo and retaining their pristine DM spikes. This process was first discussed quantitatively in Ref.~\cite{Bertone:2005xz} using a semi-analytic approach and has been refined in more recent years using numerical cosmological simulations, such as the EAGLE simulations~\cite{Schaye2015, Crain2015, McAlpine2016, EAGLE2017}, to which we will refer in the following. DM spikes surrounding IMBHs wandering in the Milky Way halo have thus been identified as potential exotic gamma-ray~\cite{Bertone:2005xz,HESS:2008ash,Bringmann:2009ip,Bertone:2009kj,Aschersleben:2024xsb,Vecchi:2025qbc,Sandick:2010yd} or neutrino~\cite{Bertone:2006nq,Freese:2022ouh} sources and as a novel potential tool for identifying particle DM, but they have never previously been discussed in the context of super-heavy DM.

\subsection{DM profiles around IMBHs}

\begin{figure*}[t]
  \centering
  \includegraphics[width=\columnwidth]{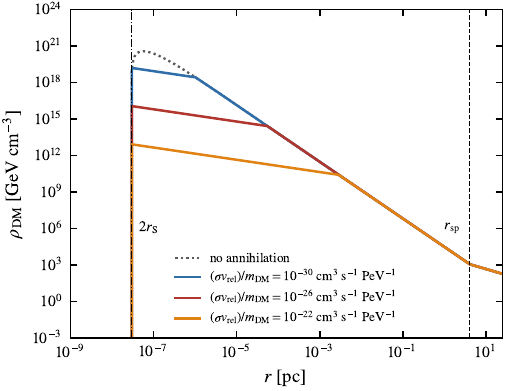}\hfill
  \includegraphics[width=\columnwidth]{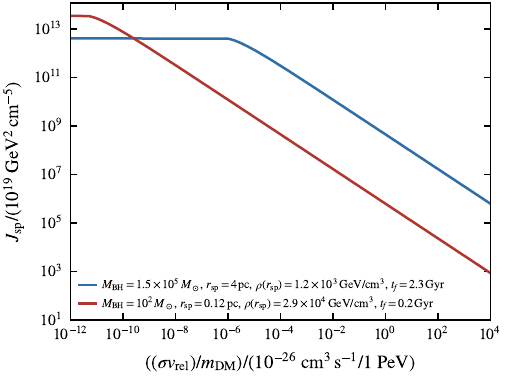}
  \caption{
  \justifying
  \emph{Left:} DM density profiles around a benchmark $M_\mathrm{BH} = 1.5\times10^5\,M_\odot$ IMBH, for three sample choices of the ratio $\sigmav/m_\mathrm{DM}$.
  The spike profile scales as $r^{-7/3}$ and is eventually softened by DM annihilations to $r^{-1/2}$ below the softening radius $r_\mathrm{sc}$, down to $2 r_S$.
  \emph{Right:} $J$-factor for the benchmark spike in the left panel (blue line), and in case of a lighter $M_\mathrm{BH}=100M_\odot$ BH (red line), as a function of the ratio $\sigmav/m_\mathrm{DM}$; the plateau corresponds to values for which annihilations do not affect the profile. The distance to the spike for both the scenarios is $D=10.7~\mathrm{kpc}$, corresponding to the median distance of the closest IMBH in each Milky Way analogue derived by the EAGLE simulation.} 
  \label{fig:spike_profile}
\end{figure*}
We will mainly consider the scenario originally proposed by Gondolo \& Silk~\cite{Gondolo:1999ef}, with the adiabatic growth of a BH at the center of a spherically symmetric and isotropic DM distribution. Exploiting adiabatic invariants, one finds that a pristine density profile with inner radial scaling $\rho_\mathrm{halo}(r) \propto r^{-\gamma}$ steepens to $\rho_\mathrm{sp}(r) \propto r^{-\gamma_\mathrm{sp}}$, with $\gamma_\mathrm{sp} = (9 - 2\gamma)/(4 - \gamma)$. In particular, we will focus on a halo density profile suggested by numerical N-body simulations, the Navarro-Frenk-White (NFW) profile~\cite{Navarro:1996gj}
\begin{align}
  \rho_\mathrm{halo}(r) = \dfrac{\rho_s}{(r/r_s)\,(1+r/r_s)^{2}}\,,
\end{align}
defined in terms of the scale radius and scale density, respectively, $r_s$ and $\rho_s$; equivalently it can be specified through its total mass $M_\mathrm{halo}$ within the virial radius $R_\text{vir}$ and the concentration parameter $c_{vir} = R_\text{vir}/r_s$. The NFW profile has $\gamma=1$, leading to $\gamma_\mathrm{sp}=7/3$. The matching condition $\rho_\mathrm{sp}(r_\mathrm{sp}) = \rho_{\mathrm{halo}}(r_\mathrm{sp})$ at the radius $r_\mathrm{sp}$ is obtained by first computing the radius $r_h$ of the BH's sphere of gravitational influence, namely the radius at which the enclosed DM halo mass is equal to twice the BH mass, and then approximating $r_\mathrm{sp} \simeq \alpha r_h$ with $\alpha = 0.2$. This closely matches the exact result obtained through adiabatic invariants, see Ref.~\cite{merritt2003singlebinaryblackholes} for details. The Newtonian approach discussed so far cannot be applied close to the BH, where general-relativistic effects take over~\cite{Sadeghian:2013laa,Ferrer:2017xwm,Caiozzo:2025mye}, breaking the power law scaling. Using again adiabatic invariants and considering now the radial action of a Schwarzschild BH geodesic, one can closely follow the particle orbits down to the smallest radius that supports stable orbits, twice the Schwarzschild radius $r_S= 2 G M_{\rm BH}$. Since there is in general a sharp separation of scales, with $2 \, r_S\ll r_\mathrm{sp}\ll r_s$, and general-relativistic corrections intervene in a region in which the pristine DM density profile can be treated as a scale-free function, the inner portion of the DM spike can be modeled by a rescaling function $\mathcal G(r/r_S)$. This function depends on $r_S$ only; it is equal to 1 at $r\gg r_S$ and smoothly matches the profile to 0 at the capture radius $2\, r_S$, see also~\cite{Vicente:2026dpe} and Appendix~\ref{sec:universal_profiles}, where a fitting function for $\mathcal G$ is provided. The spike profile then takes the form:
\begin{align}
  \label{eq:spike_density}
  \rho_\mathrm{sp}(r) \simeq         \rho_\mathrm{halo}(r_\mathrm{sp}) \left(\dfrac{r_\mathrm{sp}}{r}\right)^{\!7/3} \mathcal{G}\!\left(\dfrac{r}{r_S}\right),
\end{align}
at any radius $2 \, r_S < r \le r_\mathrm{sp}$.
A further effect may intervene at small radii, since the DM density may be so large that pair annihilations reshape it. Assuming radial shell separation, the density evolves according to~\cite{Gondolo:1999ef}:
\begin{align}
    \frac{d\rho_\mathrm{sp}}{dt} = -\frac{\sigmav}{m_\mathrm{DM}}\,\rho_\mathrm{sp}^2\,,
\end{align}
reaching an inner density plateau:
\begin{align}
   \rho(r)\simeq \mathrm{min}\left(\rho_\mathrm{sp}(r), \bar{\rho}\right)
   \quad
   \mathrm{with} 
   \quad \bar{\rho} \equiv \frac{m_\mathrm{DM}}{\sigmav\,t_{\rm age}}\,,
\end{align}
where $t_{\rm age}\equiv t_0 - t_f$ is the time elapsed since formation $t_f$, over which annihilation occurs. More accurately, taking orbital distributions into account, in the case of velocity-independent S-wave annihilation, the inner radial scaling weakens to a softer cusp, $\rho_\mathrm{sc}(r) \propto r^{-1/2}$, see Ref.~\cite{Vasiliev:2007vh}. The matching condition at the softening radius $r_\mathrm{sc}$ is defined by $\rho_\mathrm{sc}(r_\mathrm{sc}) = \rho_\mathrm{sp}(r_\mathrm{sc}) \equiv \bar{\rho}$; then, if $r_\mathrm{sc}$ exists, the $r \le r_\mathrm{sc}$ portion of the DM spike is rescaled to the soft cusp profile:
\begin{align}
   \rho_\mathrm{sc}(r) \simeq
   \min\left(
   \rho_\mathrm{sp}(r_\mathrm{sc}) \sqrt{\dfrac{r_\mathrm{sc}}{r}}
   ,\rho_{\rm sp}(r)\right)\,.
\end{align}
Summarizing, we sketch the DM density profile around an IMBH as
\begin{align}
    \rho(r) \simeq
    \begin{cases}
        \rho_\mathrm{halo}(r)
        & (r > r_\mathrm{sp})\,,
        \\
        \rho_\mathrm{sp}(r)         
        & (r_\mathrm{sc} < r \leq r_\mathrm{sp})\,,
        \\
        \rho_\mathrm{sc}(r)        
        & (2 \, r_S < r \leq r_\mathrm{sc})\,,
        \\
        0 
        & (r \le 2 \, r_S)\,.
    \end{cases}
    \label{eq:IMBHprof}
\end{align}
The approach followed here mirrors that in Ref.~\cite{Aschersleben:2024xsb} except for adding general-relativistic correction; the derived DM profile is most reliable when there is some scale separation, $2 \, r_S \ll r_\mathrm{sc} \ll r_\mathrm{sp} \ll r_s$. On the other hand, since the bulk of the signal is produced in the region around $r_\mathrm{sc}$, or within a few $r_S$ of the black hole when the soft cusp is absent, it is not necessary to further refine the profile in transition regions or when different scales overlap.

Fig.~\ref{fig:spike_profile} shows in its left panel the DM density profile around a benchmark IMBH. Using median values from the EAGLE mock catalogue, see~\cite{Aschersleben:2024xsb, Aschersleben2024_catalogue,EAGLE2017,McAlpine2016} and the discussion below in Section~\ref{sec:EAGLE_population_and_results}, we show the profile for $M_\mathrm{BH} = 1.5\times10^5\,M_\odot$, $\rsp = 4\,\mathrm{pc}$, $\rho(\rsp) = 1.2\times10^3\,\mathrm{GeV}/\mathrm{cm}^3$, and $t_f = 2.34\,\mathrm{Gyr}$. The plot shows the resulting profiles for several different values of $\sigmav/m_\mathrm{DM}$, which is the ratio that determines the position of the soft cusp. 

\subsection{Annihilation signal from individual sources}

The photon and neutrino fluxes from a given direction are obtained by summing the contributions along the line of sight (l.o.s.) and are therefore proportional to the integral of the DM pair density along it. For an angular acceptance $\Delta\Omega$, and with the conversion from mass density to number density already accounted for by the DM mass dependence in Eqs.~(\ref{eq:gammaflux}) and (\ref{eq:nu_spectrum_earth}), it is customary to define the angularly integrated $J$-factor as:
\begin{align}
   J=\int_{\Delta\Omega} \dd\Omega \int_{\rm l.o.s.} \dd l \,\rho_\mathrm{DM}^2(l)\,.
\end{align}
In our case, if the direction and angular acceptance intercept the position of an IMBH, the flux is totally dominated by the emission within the spike. If the IMBH is at distance $D=10 \,\mathrm{kpc}$ with a spike radius $r_{\rm sp}$, chosen so that $r_{\rm sp}/D$ matches the largest value in the catalogue, the angular size of the spike is:
\begin{align}
    \theta_{\rm sp}
    &= \arctan\left(\frac{r_{\rm sp}}{D}\right)
    \simeq 0.023^\circ
    \left(\frac{r_{\rm sp}}{4\,\mathrm{pc}}\right)
    \left(\frac{10\,\mathrm{kpc}}{D}\right)\,,
    \label{eq:spike_angular_size}
\end{align}
which is much smaller than the typical angular resolution of the high-energy telescopes considered below. We can therefore treat the spike as a point source and approximate its $J$-factor as:
\begin{align}
   J \simeq J_{\rm sp} = \frac{1}{D^2} \int_{V_{\mathrm{sp}}} \dd V \,\rho_\mathrm{DM}^2
   = \frac{4\pi}{D^2} \int_{2r_{\rm S}}^{r_{\rm sp}} \dd r\,r^2\rho_\mathrm{DM}^2
   \,.
   \label{eq:spike_J_factor}
\end{align}
For $\gamma=1$, and hence $\gamma_\mathrm{sp}=7/3$, about 99\% of the flux originates within $r<10 \, r_\mathrm{sc}$ when annihilations soften the inner density profile. In the absence of such softening, about 98\% originates within $2 \, r_S<r<100 \,r_S$. This strong central concentration further supports the point-source approximation and allows the spike contribution to be treated separately from the extended emission of the host subhalo and the Milky Way halo along the same line of sight.

In case softening does not occur, namely when the peak density of the dark matter spike at about $\rho_\mathrm{sp}(4r_S)$ is less than $\bar{\rho}$, and assuming $2 \, r_S\ll r_\mathrm{sp}\ll r_s$, the $J$-factor is about:
\begin{align}
    J_{\rm sp}
    &\simeq \frac{0.137}{D^2}\,\rho_{\rm sp}^2\,r_{\rm sp}^{3}\left(\frac{r_{\rm sp}}{r_S}\right)^{5/3}
    \nonumber\\
    &\simeq
    \frac{0.137\,\alpha^{8/3}}{\pi^{4/3}(2G)^{5/3}\,D^2}
    M_{\rm BH}^{-1/3} (\rho_s r_s)^{2/3}\,.
    \label{eq:Jnosoft}
\end{align}
On the other hand, if DM annihilates efficiently enough to form a soft cusp, the $J$-factor introduces an additional dependence in the induced fluxes on the annihilation cross section and the DM mass, i.e., again assuming that the characteristic scales are well separated $2 \, r_S \ll r_\mathrm{sc} \ll r_\mathrm{sp}\ll r_s$:
\begin{align}
    J_{\rm sp}
    &\simeq
    \frac{44 \pi}{10\,D^2}
    \bar{\rho}^2 r_{\rm sc}^3
    \nonumber\\
    &\simeq
    \frac{22 \pi^{1/7}\alpha^{12/7}}{5\,D^2}
    M_{\rm BH}^{6/7} (\rho_s r_s)^{3/7} 
    \left(\frac{m_{\rm DM}}{\sigmav t_{\rm age}}
    \right)^{5/7}.
    \label{eq:Jsoft}
\end{align}
Correspondingly, the leading scaling of the signals on the particle model parameters is:
\begin{align}
    \frac{\dd\Phi_i}{\dd E}
    &\propto
    \begin{cases}
        \sigmav\,m_\mathrm{DM}^{-2}
        & (\mathrm{no\ softening}),\\
        \sigmav^{2/7}\,m_\mathrm{DM}^{-9/7}
        & (\mathrm{softening}).
    \end{cases}
    \label{eq:depleted_flux_scaling}
\end{align}
In the softened regime, the flux normalization decreases more slowly with increasing DM mass or decreasing annihilation cross section than in the undepleted regime, enhancing the potential of DM spikes to probe super-heavy DM in comparison to other indirect detection targets. Still, the largest overall $J$-factors occurs for undepleted spikes, marking the most competitive regime against other currently available constraints. 

Eqs.~(\ref{eq:Jnosoft}) and (\ref{eq:Jsoft}) show also the different scalings of the $J$-factor, and hence of the fluxes, with $M_\mathrm{BH}$ and $\rho_s r_s$. In the absence of the soft cusp, a lighter BH induces a weaker pile-up of DM but this effect is compensated by extrapolating the emission down to a smaller BH capture radius, driving a mild $M_{\rm BH}^{-1/3}$ gain in the signal. When the soft cusp is formed, such compensation does not take place and the fluxes decrease as $M_{\rm BH}^{6/7}$ when the BH mass decreases. In both cases, on the other hand, the signals increase with the ambient density of DM in the pristine configuration (the derived scalings are valid within the assumed functional form of the latter).   

The right panel of Fig.~\ref{fig:spike_profile} shows the $J$-factor for the benchmark spike around an IMBH of mass $M_\mathrm{BH}=1.5\times10^5\,M_\odot$, considered in the left panel, at a distance $D=10.7~\mathrm{kpc}$, corresponding to the median distance of the closest IMBH in each Milky Way analogue derived by the EAGLE simulation. Assuming the same distance, it also shows the result in case of a lighter IMBH with $M_\mathrm{BH}=100\,M_\odot$, formed at $t_f=0.2\,\mathrm{Gyr}$, corresponding to scenario A of Ref.~\cite{Bertone:2005xz}, populated in halos at $z=18$ with virial mass $\sim10^7\,M_\odot$ (assuming Planck cosmology~\cite{Planck2013XVI} and concentration parameter $c_\mathrm{vir} = 3$, which is typical of high redshift halos~\cite{Zhao2003}, the corresponding values of the halo parameters in Eq.~\eqref{eq:IMBHprof} are: $r_\mathrm{sp} = 0.12 \,$pc, $\rho(r_{\rm sp}) = 2.9 \times 10^4 \,$GeV/cm$^3$). The displayed $J$-factors are normalized to $10^{19}\,\mathrm{GeV}^2/\mathrm{cm}^5$, a value near the upper end of those expected for Milky Way dwarf spheroidal satellites treated as point-like DM sources, see, e.g., the compilation from the literature in~\cite{LHAASO:2024upb}. They are plotted as a function of $\sigmav/m_\mathrm{DM}$, which impacts on the softening region, having normalized the mass to $1~\mathrm{PeV}$ and the cross section to $\sigmav=10^{-26}\,$cm$^3/$s, which is the cross section which saturates the $s$-wave unitarity bound from Eq.\eqref{eq:un_bound} for our reference model and associated $v_{\rm rel}$. 

The $100 M_\odot$ black hole is seeded in a halo which is three orders of magnitude lighter, but it collapsed at higher redshift when the universe was denser, so its mean density is higher. The two effects largely compensate, resulting in similar values of $\rho_s r_s$. Consequently, the difference in their $J$-factor is mostly set by the scaling with the BH mass in the case when a soft cusp forms, with a suppression of about three orders of magnitude in the J-factor for a BH that is $10^3$ times lighter. On the other hand, the formation scenario of low-mass IMBHs considered in Ref.~\cite{Bertone:2005xz} predicts that the formation in such smaller halos increases the BH population number by a factor 10, enhancing the probability of having a closer ``wandering" BH, with a $D^{-2}$ gain in the J-factor. 

\section{Detecting super heavy DM point sources with LHAASO and IceCube}
\label{sec:UHE_DM_point_source_detection}

\subsection{$\gamma$-rays: LHAASO}
\label{sec:lhaaso_model}

The detection of $\gamma$-rays at the 100~TeV energy scale and above has been boosted in the last decade by the progress in ground-based extensive air shower arrays paired with underground muon detectors, and water Cherenkov detectors. After the first detections by Tibet AS$\gamma$~\cite{2019PhRvL.123e1101A} and HAWC~\cite{2020PhRvL.124b1102A,2020PhRvL.124m1101A}, the Large High Altitude Air Shower Observatory (LHAASO) has been a game changer in the field with the detection of tens of Pevatrons~\cite{2021Natur.594...33C,LHAASO:2023rpg}. On top of the energy reach, these detectors are particularly suitable for our source population study, given their wide field of view and the high duty cycle. We consider here the detection prospects with LHAASO, which has currently the largest sensitivity, with its two instruments, the Kilometer Square Array (KM2A), sensitive to PeV energies and beyond, and the Water Cherenkov Detector Array (WCDA) mostly suitable in the sub-TeV to 20~TeV range.

For the DM mass range we are interested in, the power emitted in the energy interval between a few and 10~TeV is significant; this is the range in which imaging atmospheric Cherenkov telescopes (IACTs) have the peak of their sensitivity to point sources. IACTs have a sharp angular resolution, but a rather narrow field of view, typically about 3$^\circ$ to 5$^\circ$, and a limited dark-night duty cycle; they are then optimized to work in pointing mode rather than survey mode. The H.E.S.S. galactic plane survey~\cite{HESS:2018pbp}, the largest and most comprehensive IACT survey conducted to date, required a decade-long observation program and unfortunately covers only about $2.5\%$ of the sky. For these reasons, IACTs are not optimal for our analysis and in the following we mainly refer to LHAASO. 

We estimate the sensitivity of LHAASO to signals from DM annihilation by deriving an approximate response of its two detectors rather than directly applying published point-source sensitivities. The latter are most often obtained under the assumption of a specific spectral shape, such as a power law with a fixed spectral index, whereas the spectra from DM annihilation generally cannot be described in such a form. We thus reconstruct an approximate detector response from published observational data of the Crab Nebula~\cite{Aharonian:2020iou,LHAASO:2021zta} and estimate the expected number of signal and background events for each energy bin. For the spectrum from the Crab, we adopt a power law for KM2A~\cite{Aharonian:2020iou}, and the log-parabola for WCDA~\cite{LHAASO:2021zta}.

We translate the reported number of counts from the Crab into the effective exposure of each energy bin for each detector ($D$ refers to either KM2A or WCDA): 
\begin{align}
    \mathcal E_i^D
    &=
    \frac{N_{i}^{D}}
    {\displaystyle
    \int
    \dd E_\gamma\,P_i^D(E_\gamma)
    \frac{\dd\Phi_{\rm Crab}^{D}}{\dd E_\gamma}},
    \label{eq:lhaaso_exposure}
\end{align}
where $N_i^D$ is the observed number of events from the Crab for each detector and each bin, and $P_i^D(E_\gamma)$ is the probability that a photon of true energy $E_\gamma$ is reconstructed in bin $i$. Here, the subscript $i$ denotes the reconstructed energy bins for KM2A and $N_\mathrm{hit}$ categories for WCDA. The effective exposure $\mathcal E_i^D$ encapsulates information about the effective area, the observation time, and efficiency of event selection. 

We use this information to extrapolate that the number of events from a given source in the reconstructed-energy bin $i$ of detector $D$ can be estimated as
\begin{align}
    N_{s,i}^D
    &=\frac{T_\mathrm{exp}}{T_\mathrm{exp}^D}
    \int \mathrm{d}E_\gamma~
    \mathcal E^D_i\,
    P_i^D(E_\gamma)\,
    \frac{\dd\Phi_\gamma^{\rm obs}}{\dd E_\gamma}\,,
    \label{eq:lhaaso_signal_count}
\end{align}
where $\dd\Phi_\gamma^{\rm obs}/\dd E_\gamma$ is the photon flux from the source, including the line at $E_\gamma=m_\mathrm{DM}$. We model the energy reconstruction as a Gaussian, with the mean centered at the photon true energy and with standard deviation $\sigma_E$ extracted from the fractional energy resolution for zenith angles $20^\circ<\theta<35^\circ$ as shown in \cite{Aharonian:2020iou}. For WCDA we use Gaussians that approximately replicate the simulated true-energy distributions of each $N_{\rm hit}$ shown in Fig.~16 in Ref.~\cite{LHAASO:2021zta} divided by the $E^{-2.71}$ spectrum assumed in that simulation; the normalization of $P_i^{\rm WCDA}$ in each bin is irrelevant, since it is absorbed into $\mathcal E_i^D$ and only the product $\mathcal E_i^D P_i^D$ enters the expected counts.
$T_\mathrm{exp}$ is the elapsed (calendar) observation time implemented in our analysis, for which we conservatively assume $1\,$yr, while $T_\mathrm{exp}^D$ is the calendar duration of the Crab campaign on which each detector's exposure and background are based: $T_\mathrm{exp}^{\rm KM2A}\simeq183\,$d for the half-array and $T_\mathrm{exp}^{\rm WCDA}\simeq178\,$d for WCDA. These are calendar spans, not live or on-source times. The fraction of each day the source spends in the field of view is already contained in $\mathcal E^D_i$. The background counts $N_{b,i}^D$ are rescaled by the same factor $T_\mathrm{exp}/T_\mathrm{exp}^D$. The fact we use half array data for KM2A, we restrict the field of view to $\theta<40$°, and use a 1-yr total calendar span for the observation time should be regarded as a conservative proxy for the data actually accumulated.

Our treatment involves several simplifications, including the fact that we neglect the position dependence of the effective acceptance within each energy bin, and apply the exposure calibrated by the Crab to all sources lying in the LHAASO visible sky. The sources are treated as point-like throughout this work, as discussed in Sec.~\ref{sec:single_IMBH_sources}. We neglect the secondary $\gamma$-ray emission from inverse-Compton scattering of the $e^\pm$ produced in the annihilations. These $e^\pm$ diffuse away from the spike before radiating, so the secondary emission is spread over a region of hundreds of pc around the IMBH, i.e. an angular extent comparable to or larger than the LHAASO point-spread function for sources within a few tens of kpc, and would appear as an extended halo rather than as part of the point source. For the sources that set our sensitivity, for 1 PeV DM particle, the total power in the energy range of interest for KM2A in radiatively emitted photons is at most $\sim 10\%$ of prompt emission. Since this contribution can only increase the signal, neglecting it is conservative.

From the signal and background counts $N_{s,i}$ and $N_{b,i}$ in each energy bin $i$, the significance is estimated as: 
\begin{align}
    Z_i
    &=
    \left\{
    2\left[
    (N_{s,i}+N_{b,i})
    \ln\left(1+\frac{N_{s,i}}{N_{b,i}}\right)
    -N_{s,i}
    \right]
    \right\}^{1/2},
    \label{eq:poisson_significance_current}
\end{align}
which is $Z_i=\sqrt{{\rm TS}_{A,i}}$, with ${\rm TS}$ being the test statistic as defined in the following section and ${\rm TS}_{A,i}$ the discovery test statistic of bin $i$ evaluated on the Asimov data set, i.e. setting the observed counts equal to their expected values $N_{s,i}+N_{b,i}$~\cite{Cowan:2010js}.  We then obtain the total significance as $Z^2=\sum_i Z_i^2$ by combining the significance of all energy bins for both detectors. Here, we have approximated that the event counts in energy bins in the two detectors are statistically independent. The significance is set to zero if the source is located outside the visible region. The test statistic diverges in the limit of zero background. Still, we find that our criterion is satisfied only when at least approximately six signal events are expected even for the energy bins where the background is the lowest. Thus, we do not impose an additional requirement on the minimum number of events for detection.

Since the sources would be found in a blind search over the whole visible sky, a local excess is not a meaningful detection criterion: the look-elsewhere effect must be included. For both this analysis and the IceCube study discussed below, we follow the grid-scan approach of~\cite{IceCube:2016tpw}, in which the source position is not a free parameter of the per-point fit; instead, the scan over positions is accounted for through the number of effectively independent trials. Assuming Wilks' theorem, $\mathrm{TS}$ follows a half-$\chi^2$ distribution with one degree of freedom under the background-only hypothesis, so that the local $p$-value $p_{\rm local}$ is the probability of a standard Gaussian fluctuation above $Z$~\cite{Cowan:2010js}. We require a global $p$-value $p_{\rm global}=2.3\times10^{-2}$, i.e.\ a global $2\sigma$ excess, with  
\begin{equation}
  p_{\rm global} \simeq 1-(1-p_{\rm local})^N ,
\end{equation}
where $N=\Omega_{\rm sky}/[2\pi(1-\cos\theta_{\rm res})]$ is the number of independent sky regions, with $\theta_{\rm res}$ the detector angular resolution and $\Omega_{\rm sky}$ the solid angle in view of the detector -- for LHAASO we use the declination band described in Sec.~\ref{sec:EAGLE_population_and_results} corresponding to $\sim 7$~sr. We take the best angular resolution of each detector, which maximises $N$ and hence the threshold. For LHAASO we take $\theta_{\rm res}=0.16^\circ$, the best 68\% containment radius of KM2A, which is smaller than the best resolution of WCDA~\cite{LHAASO:2023rpg}. This gives $N\simeq2.9\times10^5$ and $Z>5.24$ ($\mathrm{TS}>27.5$). Since $Z$ is evaluated on the Asimov data set, the criterion corresponds to a 50\% probability of a global $2\sigma$ detection.

\begin{figure}[t]
\includegraphics{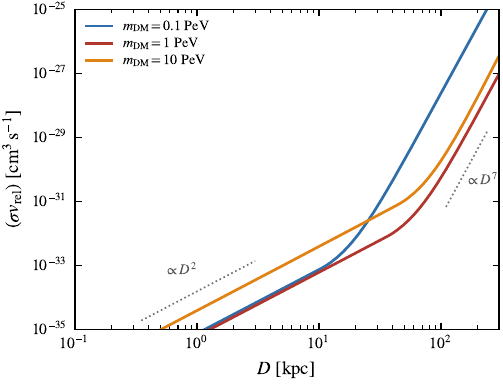}
  \caption{
  \justifying
  Projected LHAASO KM2A+WCDA global $2\sigma$ reach in the $(D,\sigmav)$ plane from the $b\bar b$ annihilation channel for our benchmark halo properties and BH mass $M_{\rm BH}=1.5\times 10^5\,M_\odot$ with DM masses: $m_{\rm DM}=0.1$ (blue), $1$ (red), and $10~{\rm PeV}$ (orange). For a given distance $D$, curves present the minimum $\sigmav$ for which an IMBH spike satisfies the detection criterion discussed in Sec.~\ref{sec:lhaaso_model}. The grey dotted lines illustrate approximate $\sigmav_{\rm det}\propto D^2$ and $D^7$ scalings, corresponding to the regimes in which the depletion by DM annihilation is negligible or efficient, respectively.}
  \label{fig:lhaaso_distance_reach}
\end{figure}
\begin{figure}[t]
\includegraphics{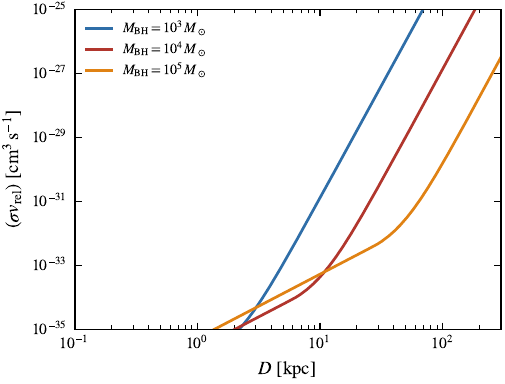}
  \caption{
  \justifying
  Projected LHAASO KM2A+WCDA global $2\sigma$ reach in the $(D,\sigmav)$ plane from the $b\bar b$ annihilation channel for $m_{\rm DM}=$1~PeV, our benchmark halo properties and BH masses: $M_{\rm BH}=10^3\,M_\odot$ (blue), $M_{\rm BH}=10^4\,M_\odot$ (red), and $M_{\rm BH}=10^5\,M_\odot$ (orange). For a given distance $D$, curves present the minimum $\sigmav$ for which an IMBH spike satisfies the detection criterion discussed in Sec.~\ref{sec:lhaaso_model}.}
  \label{fig:lhaaso_distance_reach_mass}
\end{figure}

We first study the sensitivity of LHAASO to an individual IMBH spike by using the benchmark model: $M_\mathrm{BH}=1.5\times10^5\,M_\odot$, $r_\mathrm{sp}=4\,\mathrm{pc}$, $\rho_\mathrm{sp}(r_\mathrm{sp})=1.2\times10^3\,\mathrm{GeV/cm^3}$, and $t_f=2.34\,\mathrm{Gyr}$ as introduced in Sec.~\ref{sec:single_IMBH_sources}. Fig.~\ref{fig:lhaaso_distance_reach} illustrates the annihilation cross section required for a global $2 \sigma$ detection by LHAASO of the $\gamma$-ray signal from annihilation of DM in the IMBH spike as a function of the distance $D$ to the object. The estimate is shown for several DM masses: $m_\mathrm{DM} = 0.1~\mathrm{PeV}$ (blue), $m_\mathrm{DM} = 1~\mathrm{PeV}$ (red), and $m_\mathrm{DM} = 10~\mathrm{PeV}$ (orange), for one sample two-body final state, $b\bar b$. For $m_{\rm DM}\gtrsim1$~PeV, the sensitivity is driven almost entirely by KM2A, which accounts for more than $99\%$ of the total significance, while WCDA contributes appreciably only at lower masses and for soft spectra. For this and all other plots with sensitivity bounds against distance, we only consider photon attenuation due to the CMB, since the absorption over other radiation components is generally subdominant and more relevant only close to the Galactic plane, while we do not specify a specific angular position for the benchmark IMBH.

As implied in Fig.~\ref{fig:lhaaso_distance_reach}, the behavior of sensitivity as a function of a distance $D$ reflects the effect of DM annihilation and resulting modification of an inner spike DM profile. For small $\sigmav$, the depletion of DM density is negligible, leading to a DM annihilation signal approximately proportional to $\sigmav$. Thus, the minimum detectable $\sigmav$ scales as $D^2$. On the other hand, the flux scales proportionally to $\sigmav^{2/7}$ once the soft cusp is established, {\it i.e.}, the flux scales as $\Phi_\gamma\propto\sigmav^{2/7}D^{-2}$. Correspondingly, the minimum detectable $\sigmav$ scales as $D^7$.

Fig.~\ref{fig:lhaaso_distance_reach_mass} shows the cross section sensitivity as a function of a distance $D$ for various central black hole masses. Here, we keep $\rho_s r_s$ fixed while varying $M_\mathrm{BH}$. The scalings are such that whenever depletion is negligible the minimum detectable annihilation rate scales as $\sigmav\propto M_\mathrm{BH}^{1/3}$ while for the regime where the soft cusp is established $\sigmav\propto M_\mathrm{BH}^{-3}$. 

\subsection{Neutrinos: IceCube}
\label{sec:icecube_model}

IceCube is a neutrino observatory located at the South Pole, looking for high-energy neutrinos by detecting the Cherenkov light emitted from the charged particles produced by interactions between neutrinos and ice~\cite{IceCube:2016zyt}. IceCube covers nearly the entire sky and has a high duty cycle ($\gtrsim 99\%$), making it promising for searching for a population of IMBH spikes by observing neutrinos from DM annihilation, complementing the $\gamma$-ray search by LHAASO. In this work, we primarily focus on muon neutrinos and antineutrinos because these channels allow us to reconstruct the direction of an IMBH spike precisely; they produce muons and anti-muons, leaving long track-like signatures that facilitate reconstruction of the incoming neutrino direction. This high angular resolution is helpful in point-source searches, since it reduces contamination from atmospheric neutrinos. The sensitivity depends on neutrino energy and declination because of the dependence on the atmospheric muon background and the attenuation in the neutrino flux by absorption in crossing the Earth.

To estimate IceCube's global $2\sigma$ discovery potential for each point source, we use the public 14-yr point-source data release~\cite{Abbasi:2026ehs}, restricted to the eleven IC86 seasons, with a total livetime $T_{\rm IC86} = 10.73~\mathrm{yr}$. The release contains the $\nu_\mu+\bar\nu_\mu$ effective area, tabulated in bins of energy and declination. It contains also the smearing matrices, which map the true neutrino energy and declination to the reconstructed muon energy, the point-spread angle, and the estimated angular uncertainty, as well as, the list of observed events, each with its reconstructed energy, direction, and angular uncertainty. For a point source $j$ at declination $\delta_j$, the expected number of signal events is
\begin{equation}
    \langle n_s\rangle_j=
    T_{\rm IC86} 
    \int \dd E_\nu\, A_{\rm eff}(E_\nu, \delta_j)\,\frac{\dd\Phi_{j}}{\dd E_\nu},
    \label{eq:icecube_count_current}
\end{equation}
where $\Phi_j$ is the $\nu_\mu+\bar\nu_\mu$ flux of source $j$, and $A_{\rm eff}(E_\nu,\delta_j)$ is the effective area interpolated in energy from the tabulated values $A_{\rm eff}(k,\delta_j)$ of the data release for each declination band $\delta_j$, where $k$ represents the energy bins of the tabulated values. The integration is performed over the energy interval of the neutrinos corresponding to the bin $k$. The analysis is carried out with SkyLLH, IceCube's framework for implementing custom likelihood functions and performing log-likelihood-ratio hypothesis tests~\cite{Wolf:2019hbw}. We consider a point source at declination $\delta_{\rm s}$ with the neutrino spectrum of a given DM mass and annihilation channel, and test for its signal with an unbinned maximum-likelihood point-source analysis, with likelihood
\begin{equation}
\mathcal L(n_s)=\prod_{i=1}^{N_{\rm ev}}\Big[\frac{n_s}{N_{\rm ev}}S(x_i)+\Big(1-\frac{n_s}{N_{\rm ev}}\Big)B(x_i)\Big],
\label{eq:L}
\end{equation}
where the product runs over the $N_{\rm ev}$ events of the sample (the IceCube data together with the injected signal events), each characterized by the observables $x_i=({\rm RA}_i,\delta_i,\sigma_i,E_{\mu,i})$: the reconstructed muon right ascension, declination, angular uncertainty and energy, respectively. The signal PDF is
\begin{equation}
\begin{aligned}
\label{eq:signal_probability_density}
S(x_i)&=\frac{\psi_i}{2\pi\sigma_i^2\sin\psi_i}\,e^{-\psi_i^2/2\sigma_i^2}\,S_E(E_{\mu,i}\,|\,\delta_{\rm s}),
\\
S_E(E_{\mu}\,|\,\delta_{\rm s})&=\frac{\sum_k A_{\rm eff}(k,\delta_{\rm s})\,P(E_{\mu}\,|\,k,\delta_{\rm s})\int_k\dd E_\nu\,\frac{\dd\Phi}{\dd E_\nu}}{\sum_k A_{\rm eff}(k,\delta_{\rm s})\int_k\dd E_\nu\,\frac{\dd\Phi}{\dd E_\nu}},
\end{aligned}
\end{equation}
where $\psi_i$ is the angular distance of event $i$ from the source. The spatial term is a Rayleigh point-spread function normalized on the sphere, which reduces to the two-dimensional Gaussian $e^{-\psi_i^2/2\sigma_i^2}/2\pi\sigma_i^2$ for $\psi_i\ll1$. $P(E_{\mu}\,|\,k,\delta_{\rm s})$ is obtained by marginalizing the smearing matrices of the data release over the angular variables. Since $S_E$ depends only on the shape of the flux $\Phi$ and not on its normalization, it is the same for all sources sharing a DM mass and annihilation channel.
The background PDF $B$ is instead obtained from histograms of the data events, in $\sin\delta$ for the spatial part and in $(\sin\delta, E_\mu)$ for the energy part.

The likelihood is maximized over the single free parameter $n_s\ge0$; the spectral shape is fixed by the DM model and is passed to SkyLLH as a table of $E_\nu^2\,\sum_{\alpha = e,\mu,\tau} P_{\alpha\mu}\dd N^\mathrm{f}_{\nu_\alpha+\bar\nu_\alpha}/\dd E_\nu$ per annihilation. The unshowered neutrino line at $E_\nu=m_{\rm DM}$, which cannot be represented in such a table, is included as a narrow box between $0.98\,m_{\rm DM}$ and $m_{\rm DM}$. The test statistic is
\begin{equation}
\text{TS} = 2\ln\frac{\mathcal L(\hat n_s)}{\mathcal L(0)}
 = 2\sum_{i=1}^{N_{\rm ev}}\ln\!\Big[1+\frac{\hat n_s}{N_{\rm ev}}\Big(\frac{S(x_i)}{B(x_i)}-1\Big)\Big],
\label{eq:TS}
\end{equation}
where $\hat n_s$ is the maximum-likelihood estimate of the number of signal events.

Pseudo-experiments are built as follows: $n\sim{\rm Poisson}(\langle n_s\rangle)$ signal events are drawn, each with $E_\nu$ sampled from $A_{\rm eff}\,\dd\Phi/\dd E_\nu$ and passed through the smearing matrix to obtain $E_{\mu}$, $\psi$ and $\sigma$, and placed around the source position. The background is obtained by scrambling the data in right ascension. $n_s$ is then fitted and TS computed from Eq.~\eqref{eq:TS}. Repeating this for a given injected mean $\langle n_s\rangle$ yields the distribution $f(\text{TS}\,|\,\langle n_s\rangle)$.

The detection threshold follows from the same global $2\sigma$ criterion as for LHAASO: taking the whole sky and the best angular resolution of IceCube, $\theta_{\rm res}=0.3^\circ$~\cite{IceCube:2018ndw}, gives $N\simeq1.5\times10^5$ and, once again assuming the asymptotic half-$\chi_1^2$ distribution, which we have checked in the less computationally heavy local $2\sigma$ case to be conservative, the threshold for the test statistic for a global $2\sigma$ detection is $\mathrm{TS}_{\rm thr}=26.2$. For each injected mean, we perform 100 pseudo-experiments and use them to estimate
\begin{equation}
  P_{\rm det}(\langle n_s\rangle) = P(\mathrm{TS} \ge \mathrm{TS}_{\rm thr} \mid \langle n_s\rangle),
\end{equation}
the probability that a source producing on average $\langle n_s\rangle$ events
in the sample is detected at global $2\sigma$.

We bracket $\langle n_s\rangle$ by successive doubling or halving and then interpolate to obtain the mean signal count $n_d$ at which the median TS equals $\text{TS}_{\rm thr}$ such that the global $2\sigma$ detection is a coin flip, $P_{\rm det}(n_d)=0.5$. Since $n_d$ depends only on $\delta_{\rm s}$ and on the spectral shape, we compute it on a grid in $\sin\delta_{\rm s}$ and $\log m_{\rm DM}$ for each annihilation channel, rather than separately for every point source, and interpolate it to the declination $\delta_j$ of each source and to the DM mass considered. Source $j$ is then counted as detectable when $\langle n_s\rangle_j \ge n_d(\delta_j, m_{\rm DM})$. We find that our detection criterion requires at least three signal events for any annihilation channels and DM masses considered in this work.

\begin{figure}
\includegraphics{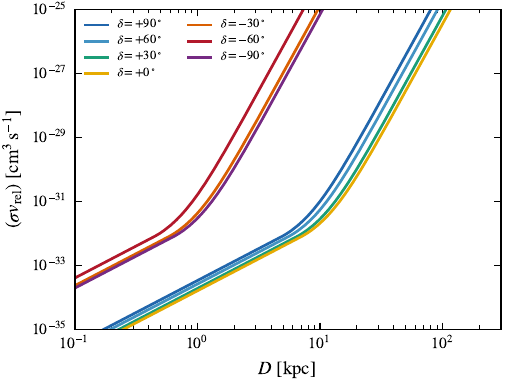}
  \caption{
  \justifying
  Projected IceCube global $2\sigma$ reach in the $(D,\sigmav)$ plane from the $b\bar b$ annihilation channel for $m_{\rm DM}=$1 PeV for a benchmark IMBH mass $M_\mathrm{BH} = 1.5\times 10^5 M_\odot$. Each curve corresponds to each declination $\delta$ of an IMBH spike, as described in the figure. For a given distance $D$, curves present the minimum $\sigmav$ for which an IMBH spike satisfies the detection criterion discussed in Sec.~\ref{sec:icecube_model}.}
  \label{fig:icecube_distance_reach}
\end{figure}

Considering the same benchmark IMBH spike introduced above for the LHAASO analysis in Fig.~\ref{fig:lhaaso_distance_reach},
Fig.~\ref{fig:icecube_distance_reach} illustrates the annihilation cross section required for a global $2 \sigma$ detection by IceCube of the neutrino signal from annihilation of DM as a function of the distance $D$ to the object. The estimate is shown for seven declinations from $-90^\circ$ to $+90^\circ$ in steps of $30^\circ$, for a dark matter mass of $1~\mathrm{PeV}$ and one sample two-body final state, $b\bar b$. For dark matter masses above 1 PeV the best declination is near the horizon, around $\delta\sim0^\circ$. This is where two competing effects are best balanced: up-going neutrinos are screened from the atmospheric-muon background by the Earth, but at PeV energies they are increasingly absorbed along the long paths through it, so near-horizontal directions combine low background with little absorption. At lower energies, where absorption in the Earth matters less, more up-going directions are preferred, with the best sensitivity around $\delta\sim30^\circ$.

\section{EAGLE population and results}
\label{sec:EAGLE_population_and_results}

\subsection{Simulated IMBH population}
\begin{figure*}[t]
  \includegraphics{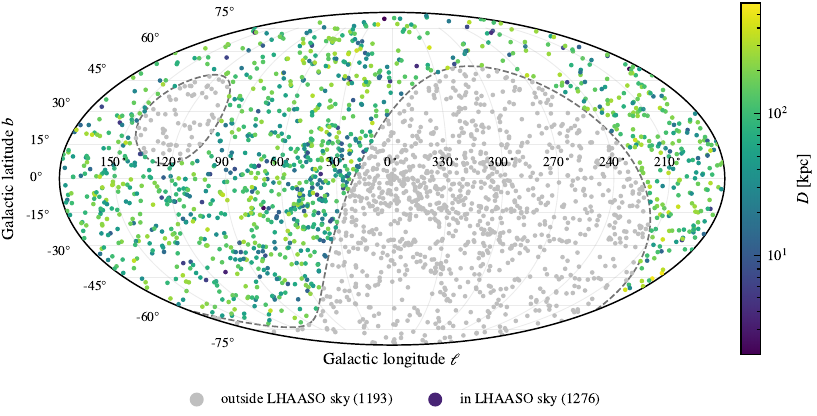}
  \caption{
  \justifying
  Distribution of the simulated IMBH population in the sky. The color of each blob indicates the distance of each IMBH from the Earth. The region outside the field of view of LHAASO is masked.}
  \label{fig:imbh_sky_map}
\end{figure*}

\begin{figure}[t]
\includegraphics{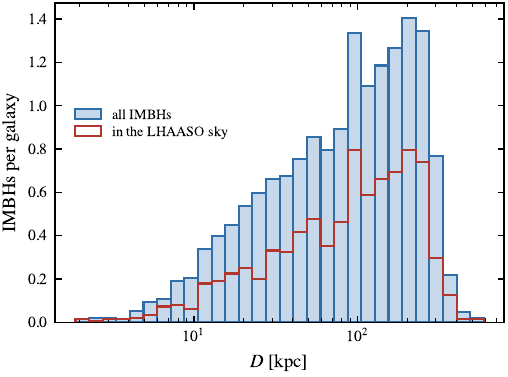}
  \caption{
  \justifying
  The average number of simulated IMBHs per Milky Way-like galaxy as a function of the distance from Earth. The blue histogram counts all IMBHs, whereas the orange histogram includes only the objects inside the LHAASO field of view.}
  \label{fig:distance_distribution}
\end{figure}

We model the population of Galactic IMBHs using the IMBH mock catalogue of Ref.~\cite{Aschersleben:2024xsb,Aschersleben2024_catalogue}, built from the EAGLE reference simulation Ref-L0100N1504~\cite{Schaye2015, Crain2015, McAlpine2016,EAGLE2017}. The catalogue selects 151 Milky Way-like host galaxies together with their satellites, and keeps only IMBHs that never underwent a merger, since a major merger can disrupt the dark matter spike. It contains 2469 IMBHs in total, with a median of 15 IMBHs per Milky Way analogue. For each IMBH, the catalogue provides the BH mass $M_{\rm BH}$, the spike radius $r_{\rm sp}$, the DM spike density at the spike radius $\rho_{\rm sp}(r_{\rm sp})$, the formation redshift $z_f$, the distance $D$ from the observer in the Solar neighborhood, and the Galactic coordinates $(\ell,b)$. 

The IMBHs' formation cannot be resolved within the EAGLE simulation. The IMBHs are seeded by assuming that all halos that reach $10^{10}\, M_\odot/h$, where $h$ is the dimensionless Hubble parameter, will contain an IMBH at their center with mass $10^{5}\, M_\odot/h$. Note that the halo seeding selection used is not model motivated and indeed different choices have produced much larger IMBH numbers, while in principle stricter criteria could also shrink the expected IMBH number even lower. 

The angular distribution of simulated IMBHs is shown in Fig.~\ref{fig:imbh_sky_map} with the color coding of each dot showing the distance from Earth if each object. The IMBH distribution is peaked towards the Galactic Center, with a slight focusing towards the Galactic plane due to dynamical friction as discussed in~\cite{Aschersleben:2024xsb}. The plot is masked with the effective LHAASO field of view, which we define as the declination band reached within a maximum zenith angle $\theta_{\max}=40^\circ$ from the LHAASO site at latitude $29.36^\circ$. Although the KM2A analysis of Ref.~\cite{Aharonian:2020iou} retains events up to $\theta = 50^\circ$, the effective area drops sharply between $40^\circ$ and $50^\circ$, so we adopt this more conservative cut; sources outside this band are assigned zero significance. Within the band we neglect the declination dependence of the exposure, which is calibrated on the Crab ($\delta \simeq 22^\circ$).

Fig.~\ref{fig:distance_distribution} shows the distribution of IMBHs, averaged over the 151 galaxy iterations, binned as a function of their distance from Earth. The blue histogram shows the distribution of all IMBHs while the superimposed red contour shows the distribution of IMBHs in the LHAASO field of view only.

For both IceCube and LHAASO the point source search is dominated by the closest IMBHs which have the largest flux (since $\Phi\propto D^{-2}$), so that any possible constraints are dominated by the closest sources. Across the 151 Milky Way-like galaxies, the closest IMBH to the Earth has a median distance of 10.7 kpc. 
\begin{figure*}[t]
  \includegraphics{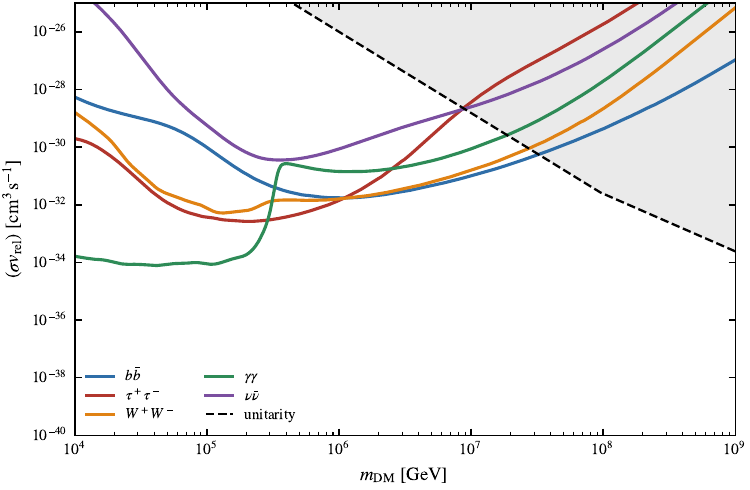}
  \caption{
  \justifying
  Projected sensitivity of LHAASO in the $(m_\mathrm{DM},\sigmav)$ plane for the selected annihilation channels ($b\bar{b}, W^+W^-, \tau^+\tau^-, \gamma\gamma$, $\nu\bar\nu$). The black dashed line corresponds to the $s$-wave unitarity bound derived by using the characteristic relative velocity of DM particles in the spike as described in the main text.
  }
  \label{fig:lhaaso_population_reach}
\end{figure*}

We now extend the preceding analysis to the IMBH population simulated by EAGLE. For a given pair of $(m_\mathrm{DM}, \sigmav)$, detectability of each IMBH is evaluated by following the discussion above. The mean of the number of detectable IMBHs in each Milky Way-like host galaxy is then
\begin{equation}
  \mu^{D}_{2\sigma} = \frac{1}{N_{\rm host}} \sum_{j=1}^{N_{\rm IMBH}}
  \begin{cases}
    \Theta\!\left(Z_j - 5.24\right), & (\text{LHAASO}),\\[2pt]
    \Theta\!\left(\langle n_s\rangle_j - n_{d,j}\right), & (\text{IceCube})
  \end{cases},
\end{equation}
where $D$ denotes either LHAASO or IceCube, and $n_{d,j}\equiv n_d(\delta_j,m_{\rm DM})$. $N_\mathrm{host} = 151$ is the number of simulated Milky Way-like galaxies, whereas $N_\mathrm{IMBH}$ is the total number of IMBHs. The projected sensitivity of the population of IMBHs is defined as $\mu_{2\sigma}^D \geq 2.3$ for each detector. Assuming that the number of IMBHs satisfying our detectability criterion defined in~\cref{sec:lhaaso_model,sec:icecube_model} follows a Poisson distribution, this criterion corresponds to a $90\%$ probability of hosting at least one such IMBH source: $P(N_{\rm det}\geq1) = 1-\exp(-\mu_{2\sigma}^D)$. Thus, we interpret this criterion as a projected sensitivity to a population of IMBHs rather than an exclusion limit on $\sigmav$. The number of detectable IMBHs per host galaxy in our catalogue is consistent with a Poisson distribution at our measured sensitivity, with variance/mean $\simeq 1$ and a zero-count fraction of 0.099, against the $e^{-2.3} = 0.100$ predicted. Requiring directly that $\geq 90\%$ of the 151 galaxies host a detectable IMBH generally gives a slightly stronger reach in $\sigmav$ and at most $30\%$ weaker one.
\begin{figure*}[t]
  \includegraphics[]{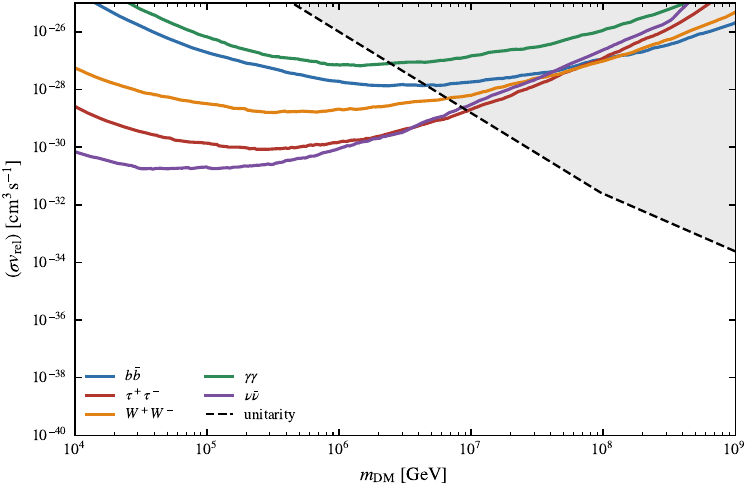}
  \caption{
  \justifying
  Projected sensitivity of IceCube in the $(m_\mathrm{DM},\sigmav)$ plane for the selected annihilation channels ($b\bar{b}, W^+W^-, \tau^+\tau^-, \gamma\gamma$, $\nu\bar\nu$). The black dashed line represents the $s$-wave unitarity bound evaluated by using the characteristic relative DM velocity for our spike, as described in the main text. The sensitivity is estimated by using the IC86 sample, corresponding to $10.73~{\rm yr}$ of exposure, and the unbinned likelihood analysis described in Sec.~\ref{sec:icecube_model}.}
  \label{fig:icecube_population_reach}
\end{figure*}
\subsection{$\gamma$-rays: LHAASO}

Fig.~\ref{fig:lhaaso_population_reach} shows the LHAASO sensitivity to the projected IMBH population. The sensitivity curves show a nontrivial dependence on both $m_\mathrm{DM}$ and the annihilation channel. As $m_\mathrm{DM}$ increases, despite the fact that the flux decreases toward higher DM masses, there is first a gain in the upreach sensitivity on $\sigmav$, since a larger fraction of the emitted power enters in the energy band where LHAASO is most sensitive to, while further increasing $m_\mathrm{DM}$ there is a net loss in the signal to background ratio. At large $m_\mathrm{DM}$, there is also a slightly larger impact from $\gamma$-ray attenuation along the line of sight. 

The $\sigmav$ curve at the larger masses displayed maybe be slightly affected by our treatment of LHAASO response which includes only energies below about $250~\mathrm{TeV}$, following available data~\cite{Aharonian:2020iou}, instead of extending up to about 1~PeV. Still, the LHAASO sensitivity peaks at 100 TeV and 1 PeV photons are those that suffer most from CMB attenuation effects, so the corrections would be small and likely only be important for the $\gamma\gamma $ channel where the non-showering emission causes a very sharp dependence of the sensitivity on the DM mass.

The projected sensitivity has dependence on the final state of DM annihilation, reflecting the different photon spectra produced by different annihilation states. For low DM masses, the $\gamma\gamma$ channel is the most sensitive thanks to the line at $E_\gamma \sim m_\mathrm{DM}$. This advantage disappears once the DM mass exceeds the upper energy limit of the LHAASO sensitivity, leaving only the signals produced in electroweak cascade processes. Among other channels, the leptonic channel ($\tau^+\tau^-$) provides the strongest sensitivities for intermediate DM masses owing to its hard spectrum, whereas hadronic channels generically lead to tighter constraints for higher DM masses because of their broad spectra. The $\nu\bar\nu$ channel is the least promising since its photon signal arises almost exclusively from EW radiation.

For reference, we also show in the projected sensitivity plots a visual benchmark for the approximate unitarity bound on $\sigmav$ assuming the $s$-wave annihilation, see Eq.~\eqref{eq:un_bound}. In general, there is no unique $v_{\rm rel}$, most of the signal will however come from the region with $v_{\rm rel}$ similar to the mean relative speed of particles at $r_{\rm sc}$. Assuming an isotropic distribution for the power law of the spike at a given $\sigmav$ and $m_{\rm DM}$ gives a velocity dispersion that varies at most by a factor ${\sim}3$ between IMBHs; hence, we use the median value and compute the relative velocity assuming an approximate local Maxwellian distribution and solve the resulting equation to obtain the visual benchmark shown in the plots. While the spikes still have a soft cusp, $v_{\rm rel}$ is evaluated at $r_{\rm sc}$ and therefore depends on $(\sigma v_{\rm rel})/m_{\rm DM}$, this gives $(\sigma v_{\rm rel})_{\rm max} \propto m_{\rm DM}^{-31/11}$. For spikes without a cusp we use the Newtonian value of $v_{\rm rel}$ evaluated at $2 r_S$ and we recover the usual $(\sigma v_{\rm rel})_{\rm max} \propto m_{\rm DM}^{-2}$.

\subsection{Neutrinos: IceCube}
 
Fig.~\ref{fig:icecube_population_reach} presents the projected sensitivity of IceCube obtained by our analysis described in Sec.~\ref{sec:icecube_model}. As in the $\gamma$-ray signal case, the resulting sensitivity depends on the DM mass as well as annihilation states. Qualitatively, the DM mass dependence of sensitivity to the IMBH population resembles that of the $\gamma$-ray signal case. At low DM masses, increasing $m_\mathrm{DM}$ improves the sensitivity. This is because increasing the DM mass shifts the neutrino spectrum toward higher energies, where background from atmospheric neutrinos is smaller and the IceCube effective area is larger. On the other hand, at high DM masses, this improvement is overcome by the decrease in the annihilation signal, leading to weaker sensitivity.

The dependence on the annihilation products follows from the different neutrino spectra for each. The $\nu\bar\nu$ channel gives the strongest sensitivity at masses below a few PeVs, for the simple reason that a large fraction of the energy is deposited at the non-showering neutrino line at $E_\nu\simeq m_{\rm DM}$, where the atmospheric background is lowest and the effective area largest. Just above that, the $\tau^+\tau^-$ channel gives the strongest sensitivity reach because it produces a rather hard neutrino spectrum. 

The same applies to $W^+ W^-$ although the neutrino spectrum is expected to be softer; the neutrinos from leptonic decays are hard whereas those from hadronic decays generate softer neutrinos. For the same reason, $b \bar b$ generates a soft spectrum, leading to the best sensitivity at high DM masses where its far larger number of neutrinos outweighs their lower energies. In contrast, $\gamma\gamma$ does not produce neutrinos either via decay or hadronization, and neutrinos are generated only through electroweak showers. Consequently, the neutrino yield is tiny, resulting in the poorest sensitivity over the mass range shown in Fig.~\ref{fig:icecube_population_reach}.

Overall, IceCube, even at the optimal declination, offers worse $\sigmav$ sensitivity than LHAASO for masses below 10 PeV, except for the $\nu\bar\nu$ channel. This is not due to a larger signal to background ratio but instead to the much larger absolute magnitude of photon signal when compared to neutrino signals due to the effective area of IceCube being orders of magnitude worse in this regime. For energies above 10 PeV, hard neutrino channels, mainly $\tau^+\tau^-$, do end up favoring IceCube as the effective area above 100 PeV is competitive with LHAASO in this regime. Nevertheless, the more accurate treatment of the LHAASO detector response would be required for a robust comparison between LHAASO and IceCube detectors, in particular, for high DM masses.

\section{Other energy bands and alternative sources}
\label{sec:comparison_with_SMBH_signal}

The IMBH population scenario outlined above may also have implications for gamma-ray observations at lower energies. In the energy range between few hundred GeV and a few TeV, the potential of detection with imaging atmospheric Cherenkov telescopes is limited by their Galactic survey coverage. Even for the most extensive surveys currently available, namely the H.E.S.S. Galactic Plane Survey~\cite{HESS:2018pbp} and the VERITAS survey of the Cygnus region~\cite{VERITAS:2018glk}, fewer than one IMBH per Milky Way analogue is expected, on average, within the footprint of either survey. Neither survey can therefore reach the threshold of $\mu=2.3$ detectable sources per galaxy required by our detection criterion, even if every IMBH within its footprint were detected.

In the range between 100~MeV and about 100~GeV, the Large Area Telescope (LAT) aboard the Fermi Gamma-ray Space Telescope, operating predominantly in all-sky survey mode since 2008, offers excellent point-source sensitivity and sky coverage. Although the emission from super-heavy DM annihilation peaks at substantially higher energies, the low-energy tail of the prompt spectrum extends into the Fermi-LAT energy range. Additional secondary emission is expected from the electrons and positrons produced in DM annihilations, most relevantly through inverse-Compton scattering off ambient radiation fields. We compute the integrated photon flux above $100$~MeV and compare it with the 10-yr Fermi-LAT point-source sensitivity at high Galactic latitudes, $\simeq1.6\times10^{-9}~{\rm cm^{-2}\,s^{-1}}$~\cite{bruel2018fermilatimprovedpass8event}, optimistically adopting this value over the entire sky. Considering prompt emission alone and fixing $\sigmav$ to the projected LHAASO sensitivity, the requirement that $\mu\geq2.3$ IMBHs per galaxy exceed the Fermi-LAT detection threshold is satisfied only for $m_{\rm DM}\lesssim15$~TeV. If the $e^\pm$ produced in DM annihilations are assumed to remain confined within the spike and radiate locally, inverse-Compton emission can exceed the prompt photon flux above 100~MeV by several orders of magnitude, extending the sensitivity to $m_{\rm DM}\simeq250$~TeV for the $b\bar b$ channel and to about $80$~TeV for the other channels. This latter estimate is clearly optimistic, as electrons and positrons are expected to diffuse away from the spike and produce spatially extended emission on angular scales potentially much larger than the Fermi-LAT point-spread function. We have also considered the opposite limiting scenario, treating the secondary emission from the entire IMBH population as a diffuse component, and find that it lies well below the diffuse extragalactic gamma-ray background measured by Fermi-LAT. A dedicated comparison with Fermi-LAT data may therefore be valuable for DM masses up to several tens of TeV, or possibly even higher, but is much less relevant at the PeV scale, which is the main focus of this analysis.

It is also instructive to compare the projected sensitivity to the IMBH population with what is achievable through searches for DM annihilation in spikes surrounding central supermassive BHs (SMBHs). We focus in particular on two relevant targets: Sgr~A$^\star$ at the Galactic center and the SMBH at the center of M31. Adopting the same spike formation scenario as for IMBHs, we first compare the corresponding $J$-factors, which, as discussed above, incorporate dependences on the distance to the source and the depletion of the inner spike due to DM annihilation.

\begin{figure}
  \includegraphics[]{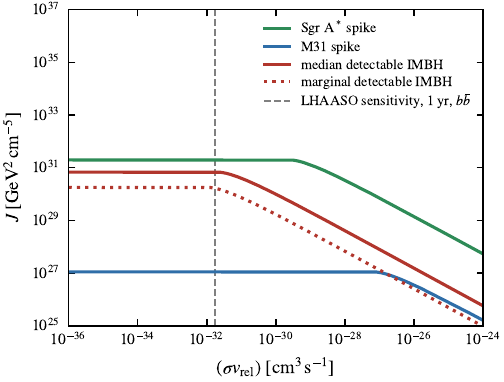}
  \caption{
  \justifying
  The $J$-factor of DM spikes around Sgr~A$^\star$ (green)~\cite{Cautun_2020,GRAVITY:2021xju} and the central SMBH in M31 (blue)~\cite{Tamm_2012,Bender:2005rq}, and two benchmark IMBHs (red), as functions of the DM annihilation cross section. The solid and dotted red lines correspond to the median and the smallest $J$-factor among the IMBH spikes detectable at the projected LHAASO sensitivity. The vertical grey dashed line indicates the projected sensitivity of a $1$-year observation by LHAASO for the annihilation cross section assuming $m_\mathrm{DM}=1~\mathrm{PeV}$ and annihilation into $b\bar b$.
  }
  \label{fig:j_factor_comparison}
\end{figure}

Fig.~\ref{fig:j_factor_comparison} illustrates the dependence of the $J$-factor on the DM annihilation cross section, for a fixed DM mass of $m_\mathrm{DM}=1~\mathrm{PeV}$, for spikes around Sgr~A$^\star$ (green), the central SMBH in M31 (blue), and two representative IMBHs (red). For Sgr~A$^\star$, we first reconstruct the initial isotropic DM distribution function through Eddington inversion~\cite{Binney2008} of the NFW halo profile prior to baryonic contraction~\cite{Cautun_2020}, characterized by $r_s=23.8~\mathrm{kpc}$ and $\rho_s=0.153~\mathrm{GeV\,cm^{-3}}$. We then follow the adiabatic growth of a central BH of mass $M_\mathrm{BH}=4.30\times10^{6}\,M_\odot$~\cite{GRAVITY:2021xju}, exploiting the conservation of general-relativistic adiabatic invariants~\cite{Sadeghian:2013laa} to derive the relativistic rest-mass density measured by a static observer. The resulting density profile is used to compute the $J$-factor, adopting a distance of $D=8.28$~kpc~\cite{GRAVITY:2021xju}. The same procedure is applied to M31, using the best-fitting NFW halo of Ref.~\cite{Tamm_2012}, with $r_s = 16.5$~kpc and $\rho_s = 0.418$~GeV/cm$^3$, a BH mass $M_\mathrm{BH} = 1.4\times10^{8}\,M_\odot$~\cite{Bender:2005rq} and distance of the source being $D = 761$~kpc~\cite{Li:2021qkc}. For both systems we assume a spike age $t_\mathrm{age} = 10$~Gyr. The two benchmark IMBHs are selected from the EAGLE population among the objects detectable at the projected $1$-yr LHAASO sensitivity for $m_\mathrm{DM}=1$~PeV and annihilation into $b\bar b$, corresponding to $(\sigma v_{\rm rel})=1.7\times10^{-32}~\mathrm{cm^3\,s^{-1}}$. Of the 348 IMBHs satisfying this criterion, we select those with the median and lowest $J$-factors. Their respective parameters are $M_{\rm BH}=2.6\times10^5\,M_\odot$, $t_f=2.4$~Gyr, $r_{\rm sp}=3.9$~pc, $\rho(r_{\rm sp})=1.7\times10^3~\mathrm{GeV\,cm^{-3}}$, and $D=22.6$~kpc, and $M_{\rm BH}=1.5\times10^5\,M_\odot$, $t_f=2.0$~Gyr, $r_{\rm sp}=6.6$~pc, $\rho(r_{\rm sp})=2.5\times10^2~\mathrm{GeV\,cm^{-3}}$, and $D=34.6$~kpc.

The plateau displayed by each curve at small $\sigmav$ corresponds to the regime in which DM annihilations are inefficient at depleting the spike, leaving the $J$-factor independent of $\sigmav$. As $\sigmav$ increases, a soft cusp forms and reduces the $J$-factor. The onset of this regime depends on $\rho_\mathrm{sp}$, $M_{\rm BH}$, and $t_\mathrm{age}$, as well as on the DM mass, and therefore occurs at different values of $\sigmav$ for the objects considered in Fig.~\ref{fig:j_factor_comparison}.
In the absence of annihilation-induced depletion, more massive black holes tend to have lower $J$-factors as explained in Sec.~\ref{sec:single_IMBH_sources}; Sgr~A$^\star$ still has a substantially larger $J$-factor than the IMBHs because of the smaller distance to Earth, whereas the spike in M31 has a significantly smaller $J$-factor both because of its more massive central black hole and the larger distance. 

\begin{figure}
  \includegraphics[]{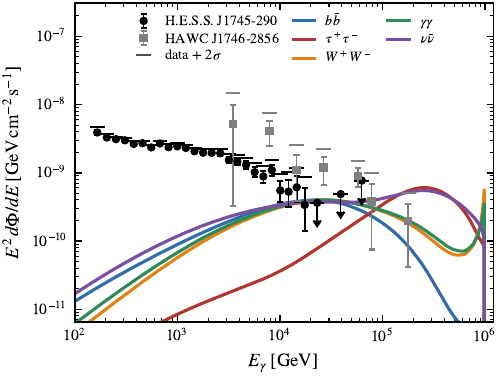}
  \caption{
  \justifying
  Predicted gamma-ray spectra from DM annihilation in the Sgr~A$^\star$ spike, compared with the spectra measured by H.E.S.S. for HESS~J1745-290 (black) and by HAWC for HAWC~J1746-2856 (gray), shown with $1\sigma$ error bars. For each of the five annihilation channels, we adopt $m_\mathrm{DM}=1~\mathrm{PeV}$ and fix $\sigmav$ to the more stringent of the approximate local $2\sigma$ upper bounds inferred from the H.E.S.S. and HAWC data. The additional horizontal segments indicate the upper endpoints of the $2\sigma$ error bars used to derive these bounds. The three highest-energy H.E.S.S. data points are upper limits, indicated by downward arrows.}
  \label{fig:sgra_spike_flux}
\end{figure}
As shown in Fig.~\ref{fig:sgra_spike_flux}, a bright gamma-ray source has been detected in the direction of Sgr~A$^\star$. At the energies relevant to this analysis, the emission has been characterized by H.E.S.S. as HESS~J1745-290~\cite{HESS:2016pst} and by HAWC as HAWC~J1746-2856~\cite{Albert:2024aaa}, the latter extending the spectral coverage beyond 100~TeV but with a poorer angular resolution hence possibly including a diffuse emission component from the Galactic center region. A signal from DM annihilations in a Galactic center spike would also be interpreted as a point source, and, having chosen $m_\mathrm{DM}= 1~\mathrm{PeV}$, we plot the predicted flux within the spike configuration specified above, taking into account attenuation by absorption on infrared, starlight, and CMB photons as discussed in Appendix~\ref{sec:photon_attenuation}. For each annihilation channel, we fix $\sigmav$ to the more stringent of the approximate local $2\sigma$ upper bounds derived from the H.E.S.S. and HAWC observations. These bounds are obtained by requiring that the predicted flux does not exceed the upper endpoint of the $2\sigma$ error bar in any energy bin or, for the three highest-energy H.E.S.S. bins, the reported upper limits. Before comparison with the data, the predicted spectra are convolved with the energy resolution of H.E.S.S.~\cite{de_Naurois_2009} and HAWC~\cite{HAWC:2019xhp}, modeled as a Gaussian in $\ln E$. Although a detailed spectral fit involving multiple sources or emission components is beyond the scope of this work, it is intriguing that our particle physics scenario could potentially account for the softer spectral index detected by HAWC.

Gamma-ray searches targeting the central region of M31 have so far yielded a detection by Fermi-LAT~\cite{Fermi-LAT:2017ztt}, extending up to about 10~GeV, with tentative evidence for spatially extended emission characterized by an angular radius of $0.38^\circ\pm0.05^\circ$. At higher energies, only upper limits have been reported by VERITAS~\cite{Bird:2015npa} and HAWC~\cite{HAWC:2020hkx}. In the following, we therefore consider the projected sensitivity of LHAASO to a point source at the center of M31, computed following the procedure described in Sec.~\ref{sec:lhaaso_model}. In computing the expected gamma-ray flux from the M31 spike, we account for absorption on CMB photons but neglect attenuation due to the interstellar radiation field within M31 itself.

\begin{figure*}[t]
  \includegraphics[]{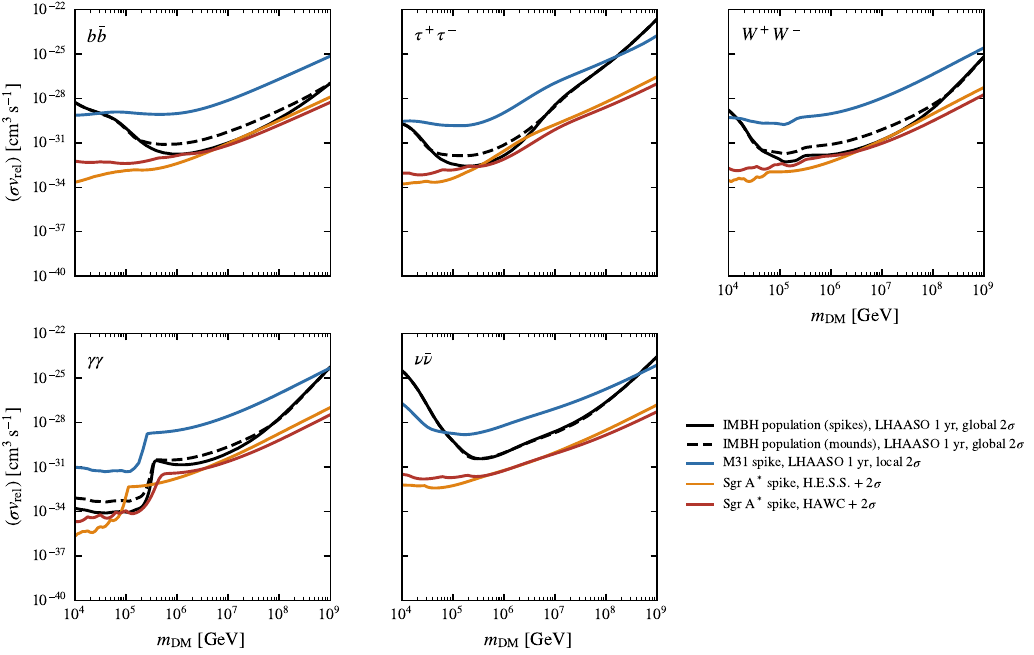}
  \caption{
  \justifying
  Comparison of the projected sensitivities from a $1$-year observation by LHAASO to DM annihilations in spikes associated with a Galactic population of IMBHs (black), against the estimated local $2\sigma$ sensitivity for a DM spike in M31 in a $1$-year observation by LHAASO (blue), and the $2\sigma$ limits from a DM spike at Sgr~A$^\star$, as inferred from observations of HESS~J1745-290 (orange) and HAWC~J1746-2856 (red). The five panels correspond to annihilation into $b\bar b$, $\tau^+\tau^-$, $W^+W^-$, $\gamma\gamma$, and $\nu\bar\nu$. The projected sensitivity to the IMBH population is shown either assuming the standard spike profile described in Sec.~\ref{sec:single_IMBH_sources} (solid) or the alternative DM mound profile from direct collapse of a supermassive star (dashed), for a global $2\sigma$ criterion.
  }
  \label{fig:constraints_comparison}
\end{figure*}

Fig.~\ref{fig:constraints_comparison} compares the projected LHAASO sensitivity to the IMBH population with the upper bounds derived from H.E.S.S. and HAWC observations of Sgr~A$^\star$ and with the projected LHAASO sensitivity to a DM spike at the center of M31. 

Searches targeting M31 become competitive only at the upper end of the DM mass range considered here, as the sensitivity to the IMBH population deteriorates more rapidly with increasing $m_\mathrm{DM}$. This difference can be partly attributed to the presence of soft spikes around IMBHs and their absence around the M31 spike for $\sigmav$ corresponding to the upper bound. In the presence of a soft cusp, the annihilation flux grows sublinearly with $\sigmav$. Thus, the flux from IMBHs increases more slowly with $\sigmav$, meaning that an increasing fraction of flux falling outside the energy sensitivity range of LHAASO results in a rapid deterioration of sensitivity. In addition, the M31 spike is a target at a known position, for which a local $2\sigma$ criterion applies, whereas a blind search for IMBHs across the LHAASO field of view requires a more stringent global detection threshold.

Taken at face value, the upper bounds derived for the Sgr~A$^\star$ spike are generally more stringent than the projected sensitivity to the IMBH population, although the two become competitive in several regions of the parameter space. We emphasize again, however, that the Sgr~A$^\star$ bounds rely on specific assumptions regarding spike formation, subsequent evolution, and the surrounding astrophysical environment, whose applicability to the Galactic center remains uncertain. Non-adiabatic or off-center BH growth~\cite{Ullio:2001fb}, past major mergers~\cite{Merritt:2002vj}, and the cumulative effects of gravitational heating by the dense nuclear star cluster and compact-object inspirals~\cite{Merritt:2003qk,Bertone:2005hw,Karydas:2026ctq} can all substantially reduce the central DM density and, consequently, the predicted annihilation signal. Quantifying the impact of these processes on an individual massive spiral galaxy is particularly challenging. The IMBH population offers a complementary and potentially more robust approach. The impact of mergers is already incorporated into the underlying numerical simulation, while assuming a larger fraction of disrupted spikes leads to a gradual deterioration of the projected sensitivity. Moreover, wandering IMBHs are more likely to inhabit environments with low stellar densities, providing favorable conditions for spike survival. The main uncertainties in this scenario are therefore associated with the BH seeding mechanism and the early stages of BH growth.

To assess the impact of this latter point, we make a final check considering an alternative BH formation scenario. As also illustrated by the two benchmark IMBHs in Fig.~\ref{fig:j_factor_comparison}, the projected LHAASO sensitivity probes a region of DM parameter space in which many IMBH spikes lie close to the transition between negligible annihilation-induced depletion and the formation of a soft cusp. Hence, it is actually relevant to accurately model the DM profile all the way down to the Schwarzschild radius $r_S$ with the general-relativistic formalism we are using -- implementing a power-law extrapolation and a sharp cutoff at $2\,r_S$, as most often done in the literature, would lead to a significant overestimate of the predicted fluxes. Departures from adiabatic BH growth can also substantially modify the density profile at these small radii. We therefore consider an alternative scenario in which a supermassive star form first before undergoing instantaneous collapse into a BH. In the absence of subsequent adiabatic BH growth, the standard spike is replaced by a so-called ``mound'' profile~\cite{Caiozzo:2025mye}, characterized by a lower density in its innermost region. This alternative configuration is implemented by replacing $\mathcal{G}(x)$ in Eq.~\eqref{eq:spike_density} with $\mathcal{G}_m(x)$, given in Eq.~\eqref{eq:gmf} of Appendix~\ref{sec:universal_profiles}. The dashed curves in Fig.~\ref{fig:constraints_comparison} illustrate the impact of adopting the mound profile on the projected sensitivity to the IMBH population. The largest suppression occurs in the absence of annihilation-induced depletion, where the mound profile reduces the $J$-factor of each IMBH by a factor of approximately $5.6$. Since the annihilation flux scales linearly with $\sigmav$ in this regime, the projected sensitivity to the annihilation cross section deteriorates by the same factor. If instead DM annihilations efficiently reshape the inner density profile inducing the formation of a soft cusp, the differences between the two configurations are progressively washed out, and the corresponding sensitivity curves converge. Close to the transition between the two regimes, the mound profile can even yield slightly stronger sensitivities, by up to $\sim20\%$, owing to its marginally higher density at radii of a few tens of $r_S$. The magnitude of these effects depends on the compactness of the progenitor supermassive star, for which we have adopted representative values from Ref.~\cite{Caiozzo:2025mye}. Nevertheless, for realistic progenitor models, the impact on the projected sensitivity is likely to remain below an order of magnitude and should therefore not qualitatively alter our conclusions. Furthermore, the direct-collapse scenario considered here represents an extreme limiting case, in which no subsequent phase of adiabatic BH growth takes place. Even a modest amount of post-collapse adiabatic growth would tend to reduce the differences between the mound and spike profiles. The comparison presented here thus provides a conservative estimate of the uncertainties associated with the early stages of BH formation and growth.

\section{Discussion and Conclusions}
\label{sec:discussion_and_conclusions}

We have studied the possibility of detecting annihilating super-heavy DM by searching for exotic point sources with very-high-energy gamma-ray and neutrino telescopes. Such signals are predicted at a detectable level in the case of DM spikes surrounding intermediate-mass black holes (IMBHs), wandering in the Milky Way DM halo and associated with (possibly dark) subhalos. A concrete realization of such a scenario has been implemented based on results from the EAGLE numerical simulations of Milky Way-like galaxies.

The new detection channel for super-heavy DM proposed here is particularly appealing since the signal is generically expected to be much larger and, possibly, to exhibit a milder scaling with the DM particle mass $m_\mathrm{DM}$ and the pair annihilation cross section $\sigmav$ compared to conventional DM indirect detection signals. In the case of an initial spherically symmetric and isotropic NFW profile describing the DM density in the subhalo (with an inner radial logarithmic slope equal to $-1$), the adiabatic growth of an IMBH at its center drives the formation of a much denser DM spike, with the logarithmic slope of the radial profile steepening to $-7/3$. This boosts pair annihilation signals, while DM pair annihilations themselves may subsequently soften the spike to $-1/2$ at radii smaller than an inner softening radius. Under these hypotheses, and assuming that softening takes place, which is often the case even for fairly small $\sigmav$ or very large $m_\mathrm{DM}$, and treating $m_\mathrm{DM}$ and $\sigmav$ as independent quantities when scanning the DM model parameter space, the induced fluxes of gamma rays and neutrinos are approximately proportional to $m_\mathrm{DM}^{-9/7}$ and $\sigmav^{2/7}$, rather than $m_\mathrm{DM}^{-2}$ and $\sigmav$, respectively, as is usually the case for DM annihilation signals. This makes this channel progressively more competitive and appealing when moving into the super-heavy DM mass range.

Since we are targeting exotic sources whose locations in the Milky Way can only be addressed at a statistical level, we have considered the potential of detectors with large fields of view, focusing our discussion on LHAASO and IceCube. The DM sources have a small angular size compared to the angular resolution of these detectors and hence will appear point-like. Concerning their expected spectra, it is the dominant SM final state in DM annihilations that determines the fragmentation and radiative emission chains producing gamma rays and neutrinos, as modeled here using HDMSpectra, and hence, together with the value of $m_\mathrm{DM}$, the emission energy spectrum -- identical for all sources. In general, hadronic channels tend to predict broader and softer spectra compared to leptonic final states, while the spectra from weak-interaction gauge boson channels lie in between. We have also considered the case of direct annihilations into two photons or neutrinos, which obviously give the hardest spectra for the corresponding fluxes, peaking at $m_\mathrm{DM}$ but still smeared towards lower energies by large electroweak corrections. These corrections, especially for the very heavy masses considered here, efficiently redistribute the injected energy among other SM species. In all these cases, the resulting spectra are, in general, rather different from those expected from standard astrophysical sources; e.g., they cannot be characterized by a single spectral index, and hence require a dedicated analysis of the detector responses to derive sensitivities.

Within a given formation scenario for the IMBHs, we expect all DM sources to have comparable power, and hence, for given $m_\mathrm{DM}$ and $\sigmav$, the most crucial scaling of the flux is with the inverse square of the distance to individual IMBHs. We have shown that LHAASO and IceCube have the potential to detect these sources even at distances beyond several tens of kpc in large portions of the parameter space, e.g., for DM masses at the PeV scale and annihilation cross sections well below the conventional benchmark given by the maximum value allowed by partial-wave unitarity. This makes our scenario already interesting in connection with LHAASO unidentified sources or a dedicated analysis with IceCube.

We have examined our target parameter space more closely, considering the specific framework explored by the EAGLE simulations. The DM signal is again dominated by a small subset of IMBHs located close to Earth rather than by the majority of the IMBH population. The projected detectability of the signal depends on the properties of the IMBH population, such as its spatial distribution, formation times, and spike parameters. Thus, the derived sensitivity needs to be interpreted as conditional rather than as an IMBH model-independent constraint. We find that the $\gamma$-ray and neutrino fluxes provide complementary probes. LHAASO tends to probe larger portions of the parameter space, especially in the case of hadronic and electroweak gauge boson final states, also favored by its large exposure and rather homogeneous coverage of a large portion of the sky, and only partially limited by photon absorption on background radiation fields. IceCube is more sensitive to the neutrino-antineutrino channel and, in a limited portion of the parameter space, to charged-lepton final states, with the detector response depending more crucially on the peak energy range of the neutrino yield and the declination of the source.

Our results are based on a realistic population model, drawing on a mock catalogue of Milky Way analogues that accounts for the cosmological evolution of IMBHs and assumes the disruption of DM spikes whenever a BH merger occurs. Major mergers are indeed believed to be among the most efficient mechanisms for destroying DM spikes after their formation. Several additional sources of uncertainty remain, however, and are more difficult to quantify. These include the IMBH formation mechanism and its implementation within the cosmological structure formation framework, particularly the adopted BH seeding prescription. Further uncertainties concern the growth history and local environment of individual BHs, which determine whether the conditions for the formation and survival of dense DM spikes are met. To assess the impact of departures from adiabatic BH growth, we have considered alternative DM mound profiles resulting from the formation of a supermassive star and its subsequent collapse into a BH, finding a relatively modest impact on our projected sensitivities. Other depletion mechanisms, such as gravitational scattering off stars and compact objects, are expected to be considerably less efficient for wandering IMBHs than for SMBHs residing in the dense nuclear environments of massive galaxies. We have emphasized these considerations when comparing the projected sensitivity to the IMBH population with constraints derived from individual targets, such as an eventual DM spike at the Galactic center.

Our findings motivate dedicated searches for the proposed signal in the data already accumulated by LHAASO and IceCube, incorporating a more refined modeling of the instrumental response and exploiting the joint spectral and spatial information. The observational coverage of the ultra-high-energy sky is expected to improve substantially in the coming years. The proposed Southern Wide-field Gamma-ray Observatory (SWGO)~\cite{SWGO:2025taj} will complement LHAASO's sky coverage, providing also access to the Galactic center region, while the Cherenkov Telescope Array Observatory (CTAO)~\cite{2019scta.book.....C} will enable targeted observations of individual sources with improved sensitivity at multi-TeV energies and beyond. In the neutrino sector, KM3NeT is beginning to complement IceCube~\cite{KM3NeT:2025npi}, with several next-generation observatories currently under development. Together, these facilities offer exciting prospects for complementary multi-messenger searches for DM annihilation in IMBH spikes, further extending the reach of indirect detection into the largely unexplored super heavy DM mass regime.

\section{Acknowledgements}
We would like to thank Matteo Cerruti, Gordan Krnjaic, Kohta Murase, and Filippo Sala. R.C. thanks Theophanes Karydas for useful discussions about the Galactic center spike. R.C., T.O., and P.U. are partly supported by INFN initiatives Theoretical Astroparticle Physics (TAsP). Generative AI tools, including Claude and ChatGPT, were used to assist with editing of limited parts of the text, code implementation, and to confirm mathematical results. The authors take full responsibility for the content of the manuscript.

\appendix

\section{Photon attenuation}
\label{sec:photon_attenuation}
Photons, while traveling in the Galaxy, mainly undergo pair production ($\gamma + \gamma_\mathrm{bg} \to e^+ + e^-$)~\cite{Nikishov:1961, Gould:1967zza}. In this section, we account for this effect by estimating the optical depth corresponding to a high-energy photon annihilating with photons from the cosmic microwave background (CMB), infrared (IR) radiation, and starlight (SL). For simplicity, we neglect the double pair production ($\gamma + \gamma_\mathrm{bg} \to 2 e^- + 2 e^+$)~\cite{Cheng:1970zb} since its contribution is negligible for Galactic propagation. We also neglect muon and hadron-producing processes because the energy scale of our interest is not high enough for those processes to be efficient.

The optical depth due to pair production is given by
\begin{align}
    \label{eq:optical depth}
    \tau^i_{\gamma\gamma} = \int^{D}_0\mathrm{d}\chi \int\int \mathrm{d}\theta\mathrm{d}\varepsilon~\sigma_{\gamma\gamma} \frac{\mathrm{d}n_i}{\mathrm{d}\varepsilon}(\varepsilon,\mathbf{r}(\chi)) \frac{1-\cos\theta}{2} \sin\theta,
\end{align}
where $i$=CMB, IR, SL denotes background photons contributing to the pair production, $\theta$ is the angle between momenta of two incoming photons, $\varepsilon$ is the energy of a background photon, and $\chi$ is a line-of-sight parameter and $\mathbf{r}$ is the galactic position. 

The pair production cross section $\sigma_{\gamma\gamma}$ is given by
\begin{align}
    \sigma_{\gamma\gamma} = \frac{\pi\alpha^2_\mathrm{EM}(1-\beta^2)}{2m_e^2} \left[ (3 - \beta^4) \ln \left(\frac{1+\beta}{1 - \beta}\right) - 2 \beta (2 - \beta^2)\right],
\end{align}
where $\beta = \sqrt{1 - 1/s}$, $s = \varepsilon E_\gamma (1 - \cos\theta)/(2 m_e^2)$, and $\alpha_\mathrm{EM} \simeq 1/137$ is the fine-structure constant. 

For a fixed background photon energy, this cross section is large not too far above the kinematic threshold, meaning that each background radiation field efficiently induces attenuation at different $\gamma$-ray energies. CMB photons dominantly absorb $\mathrm{PeV}$-scale $\gamma$-rays, whereas infrared and optical photons attenuate lower energy $\gamma$-rays. The effect of attenuation also depends on the location of each IMBH in the Milky Way. 

$n_i$ in \cref{eq:optical depth} is the number density of the background photon field. For CMB, 
\begin{align}
    \frac{\mathrm{d}n}{\mathrm{d}\varepsilon}\bigg|_\mathrm{CMB} = \frac{\varepsilon^2}{\pi^2} \frac{1}{e^{\varepsilon/T_\mathrm{CMB}} - 1}.
\end{align}
The temperature of CMB photons is $T_\mathrm{CMB} = 2.73~\mathrm{K}$. Correspondingly, we get
\begin{align}
    \tau^\mathrm{CMB}_{\gamma\gamma} = - \frac{4 T_\mathrm{CMB} D}{\pi^2 E_\gamma^2} \int^\infty_{m_e} \mathrm{d} \varepsilon_c~\varepsilon_c^3 \sigma_{\gamma\gamma} \ln\left[ 1 - e^{- \frac{\varepsilon_c^2}{E_\gamma T_\mathrm{CMB}}} \right],
\end{align}
where $\varepsilon_c \equiv \sqrt{\varepsilon E_\gamma(1-\cos\theta)/2}$, which corresponds to a half of the center-of-mass energy of this annihilation process, and thus, the threshold of pair-production is given by $\varepsilon_c = m_e$.

\begin{figure}[t]
  \includegraphics{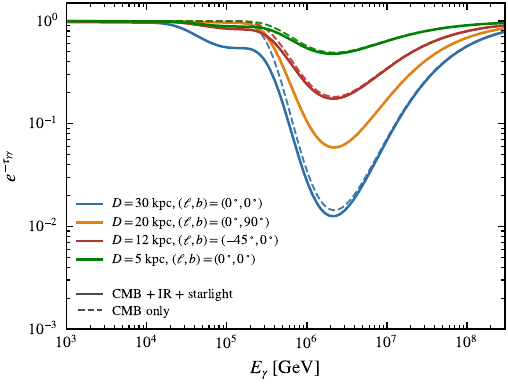}
  \caption{
  \justifying
  Photon survival probability $e^{-\tau_{\gamma\gamma}}$ as a function of photon energy for several example locations in the Galaxy. The solid lines include attenuation due to the CMB, infrared background, and starlight, with the latter two contributions estimated using data in {\tt GALPROP}. On the other hand, dashed lines only include the annihilation with the CMB. The higher-order pair production and attenuation on hadronic processes are neglected.}
  \label{fig:attenuation_comparison}
\end{figure}

For SL and IR photons, the information of their number density is taken from the 3D F98 model of Ref.~\cite{Porter:2017vaa}, distributed in {\tt GALPROP}~\cite{Porter:2021tlr}. The total optical depth is given by summing over each contribution, i.e. $\tau_\mathrm{\gamma\gamma} = \tau_\mathrm{\gamma\gamma}^\mathrm{CMB} + \tau_\mathrm{\gamma\gamma}^\mathrm{SL} + \tau_\mathrm{\gamma\gamma}^\mathrm{IR}$.

Fig.~\ref{fig:attenuation_comparison} compares the total attenuation as a function of photon energy for a few possible IMBH positions. The example locations are one at 5 kpc pointing straight towards the galactic center, one 20 kpc just above Earth's position on the galactic plane, one offset $90^\circ$ with respect to Earth's position on the plane and one 30 kpc away on the line passing through the Galactic Center. The CMB only attenuation is also shown as a dashed line.

While the infrared and optical radiation fields can contribute, especially for energies below the PeV range, we find that their contribution is often subdominant for the nearby IMBHs, which are those which dominate our projected sensitivity. 
\section{Universal Spike and Mound Shape Factors}
\label{sec:universal_profiles}

Consider the inner region of the host halo, where the NFW profile reduces to the cusp $\rho(r) = \rho_0 r_0/r$ (for NFW, $\rho_0 r_0 = \rho_s r_s$). Its potential is linear in radius, $\Phi(r) = \Phi(0) + k\,r$ with $k \equiv 2\pi G\rho_0 r_0$. Measuring the energy per unit mass from the bottom of the well, $E = v^2/2 + k\,r \geq 0$, Eddington's formula gives the exact isotropic distribution function~\cite{Gondolo:1999ef}
\begin{equation}
    f(E) = \frac{3}{4\sqrt{2}}\,\frac{G\rho_0^2 r_0^2}{E^{5/2}}\,.
    \label{eq:fGS}
\end{equation}
In the same variables the radial action of an orbit with angular momentum $L$ is
\begin{equation}
    I_r(E,L) = \frac{1}{\pi}\int_{r_\mathrm{p}}^{r_\mathrm{a}} \mathrm{d}r\,
    \sqrt{2\left(E - k\,r\right) - \frac{L^2}{r^2}}\,,
    \label{eq:Ir_cusp}
\end{equation}
with $r_\mathrm{p}$ and $r_\mathrm{a}$ the turning points.

Under adiabatic changes of the potential, $f_\mathrm{f}(I_r,L) = f_\mathrm{i}(I_r,L)$; the final spike is then fixed by how the initial distribution function depends on the actions, and how the actions of the final orbits depend on the BH mass.

To make the dependence of the initial actions on the orbit explicit, we measure radii in units of the radius $E/k$ at which a particle of energy $E$ comes to rest, $u = r/(E/k)$, and introduce the dimensionless combination
\begin{equation}
    q \equiv \frac{k\,L}{E^{3/2}}\,.
\end{equation}
With $\mathrm{d}r = (E/k)\,\mathrm{d}u$, the argument of the square root in Eq.~\eqref{eq:Ir_cusp} becomes
\begin{equation}
    I_r(E,L) = \frac{E^{3/2}}{\pi k}\int_{u_\mathrm{p}}^{u_\mathrm{a}} \mathrm{d}u\; \sqrt{2(1-u)-\frac{q^2}{u^2}}
    = \frac{E^{3/2}}{k}\;a(q)\,.
    \label{eq:Ir_scaling}
\end{equation}
The turning points $u_\mathrm{p,a}$ are the roots of $2u^2(1-u) = q^2$, so they, and hence the integral, depend on $q$ alone; $a$ is a fixed dimensionless function, independent of $\rho_0 r_0$. $q$ ranges from $0$ (radial orbits) to $q_\mathrm{c} = \sqrt{8/27}$ (circular orbits). By definition of $q$, the angular momentum takes the same form, $L = (E^{3/2}/k)\,q$. An orbit is thus specified by its energy $E$, which sets its size, and by its shape $q$; orbits with the same $q$ are rescaled copies of one another, and both actions grow as $E^{3/2}$ at fixed shape. Inverting at fixed $q$, $E = [k\,I_r/a(q)]^{2/3}$, and since the ratio $L/I_r = q/a(q)$ depends only on the shape, Eq.~\eqref{eq:fGS} becomes 
\begin{equation}
  f_\mathrm{i}(I_r,L) = \frac{3}{4\sqrt{2}}\,G\rho_0^2 r_0^2\;(k\,I_r)^{-5/3}\;a(q)^{5/3}\,.
    \label{eq:f_actions} 
\end{equation}
Close to the BH the radial action of a Schwarzschild geodesic with conserved energy per unit rest mass $\mathcal{E}$ and angular momentum $L$ is~\cite{Sadeghian:2013laa}
\begin{equation}
    I_r(\mathcal{E},L) = \frac{1}{\pi}\int_{r_\mathrm{p}}^{r_\mathrm{a}} \mathrm{d}r\,
    \frac{\sqrt{\mathcal{E}^2 - \left(1-\dfrac{r_S}{r}\right)\left(1+\dfrac{L^2}{r^2}\right)}}{1-\dfrac{r_S}{r}}\,,
\end{equation}
where $r_S$ is the only length scale. Writing $r = r_S\,x$ and $L = r_S\,\mathcal{L}$, so that $\mathrm{d}r = r_S\,\mathrm{d}x$ and $L^2/r^2 = \mathcal{L}^2/x^2$, this becomes
\begin{equation}
    I_r(\mathcal{E},L) = \frac{r_S}{\pi}\int_{x_\mathrm{p}}^{x_\mathrm{a}} \mathrm{d}x\,
    \frac{\sqrt{\mathcal{E}^2 - (1-1/x)(1+\mathcal{L}^2/x^2)}}{1-1/x}\,,
    \label{eq:Ir_BH_scaling}
\end{equation}
where the turning points $x_\mathrm{p,a}$, the roots of $\mathcal{E}^2 = (1-1/x)(1+\mathcal{L}^2/x^2)$, depend only on $(\mathcal{E},\mathcal{L})$. As in the Newtonian case, the actions only depend on the orbital shape $(\mathcal{E},\mathcal{L})$, such that the actions of the final orbits simply scale as $r_S \propto M_\mathrm{BH}$, such that
\begin{equation}
    I_r = r_S\;\hat{a}({\mathcal{E}},\mathcal{L})\,,\qquad L = r_S\;\mathcal{L}\,,
\end{equation}
where $\hat{a}$ is again a fixed dimensionless function.

Inserting the final actions into Eq.~\eqref{eq:f_actions},
\begin{equation}
    f_\mathrm{f}(\mathcal{E},\mathcal{L}) =
  {\frac{3}{4\sqrt{2}}\,G\rho_0^2 r_0^2\,\big(k\,r_S\big)^{-5/3}}
    {\left(\frac{a(q)}{\hat{a}(\mathcal{E},\mathcal{L})}\right)^{5/3}}.
    \label{eq:f_final}
\end{equation}
Here, $q$ is a function of $(\mathcal{E},\mathcal{L})$ through the equation
\begin{equation}
    \frac{q}{a(q)} = \frac{\mathcal{L}}{\hat{a}(\mathcal{E},\mathcal{L})}.
\end{equation}
Since the original orbital mapping is one to one, it must be the case that $q(\mathcal{E},\mathcal{L})$ is a single-valued function of the final orbit. Every BH thus populates the same set of orbits, of fixed shape in units of $r_S$, with the same relative weights; the halo and the BH mass only set the overall amplitude. After integration over these orbits, the density keeps this structure, and using \eqref{eq:f_final} we can write 
\begin{equation}
\begin{aligned}
    \rho(r) = \frac{3\pi}{\sqrt{2}}{G\rho_0^2r_0^2\,\big(k\,r_S\big)^{-5/3}}\;\times\;\frac 1{x^2\sqrt{1-1/x}}\\
    \int_{\mathcal{E}_\mathrm{min}(x)}^{1}
    \int_{\mathcal{L}_\mathrm{min}(\mathcal{E})}^{\mathcal{L}_\mathrm{max}(\mathcal{E})} \frac{\mathcal{E}\,\mathcal{L}\,\left(\frac{a(q(\mathcal{E},\mathcal{L}))}{\hat{a}(\mathcal{E},\mathcal{L})}\right)^{5/3} \;\;\mathrm{d}\mathcal{L} \mathrm{d}\mathcal{E}}
         {\sqrt{\mathcal{E}^2-\left(1-\dfrac{1}{x}\right)\left(1+\dfrac{\mathcal{L}^2}{x^2}\right)}}\,.
\end{aligned}
\end{equation}
Since everything in the integral only depends on $x$, we can write 
\begin{equation}
    \rho(r) =\frac{3\pi}{\sqrt{2}}\,G\rho_0^2r_0^2\,\big(k\,r_S\big)^{-5/3} \;\zeta(r/r_S)\,,
\end{equation}
where $\zeta(r/r_S)$ is the same for all profiles and BH masses. For $r \gg r_S$ one recovers the Newtonian spike, $\zeta(r/r_S)\rightarrow C (r/r_S)^{-7/3}$ where $C\approx 0.123$ is a fixed numerical value. Hence, using $\rho_N=\rho_\mathrm{halo}(r_\mathrm{sp})\,(r/r_\mathrm{sp})^{-7/3}$,
\begin{equation}
    \rho(r) \simeq \rho_\mathrm{N}(r)\;{\mathcal G}(r/r_S)\,,\qquad {\mathcal G}(x) \equiv \frac{
    \zeta(x)}{C\,x^{-7/3}}\,,
\end{equation}
with $\mathcal{G}$ the same function for every BH mass and halo normalisation. It vanishes at the capture radius $2\,r_S$ and tends to unity for $r \gg r_S$.

The same reasoning applies to the ``mound'' profiles produced when the BH forms through the direct collapse of a supermassive star (SMS)~\cite{Caiozzo:2025mye}. In that scenario the SMS, modelled as a uniform-density star of mass $M$ and radius $R_\star$, first grows adiabatically at the centre of the cusp, then undergoes Oppenheimer--Snyder collapse, which breaks adiabaticity and needs a full evolution of the distribution function through the collapse. Neither step introduces a new scale for the dark matter beyond the star itself. During the adiabatic growth, the interior and exterior metrics depend on $r$ only through $r/r_S$ and the compactness $R_\star/r_S$. The actions of the orbits in the fully formed star are therefore $r_S$ times dimensionless functions of the orbital shape and of $R_\star/r_S$, exactly as for the Schwarzschild orbits above. Since the initial distribution function, Eq.~\eqref{eq:f_actions}, is the same homogeneous function of the actions, the distribution function inside the star is again the amplitude $\frac{3}{4\sqrt{2}}G\rho_0^2r_0^2\,(k\,r_S)^{-5/3}$ times a universal function of the orbit. The OS collapse is then a deterministic map of each orbit through the collapsing interior up until the orbits exit into the Schwarzschild metric. In units of $r_S$, both the OS solution and the geodesic equations depend only on $R_\star/r_S$. The collapse therefore transports this universal distribution function into a final one of the same form, and the resulting density reads
\begin{equation}
    \rho_\mathrm{mound}(r) = A\;\mathcal M\!\left(r/r_S;\,R_\star/r_S\right),
\end{equation}
with the same amplitude $A=\frac{3\pi}{\sqrt{2}}\,G\rho_0^2r_0^2\,\big(k\,r_S\big)^{-5/3}$ as the adiabatic spike.
\begin{figure}[t]
    \centering
    \includegraphics{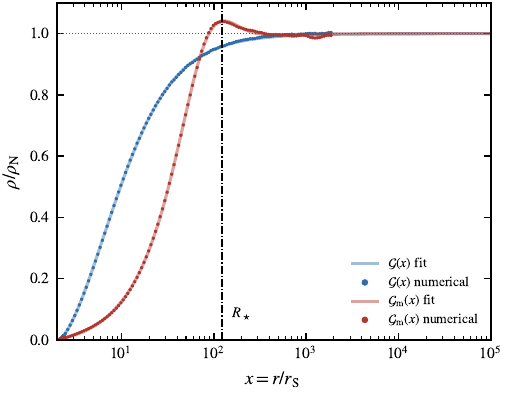}
    \caption{
    \justifying
    Relativistic rescaling functions $\rho/\rho_\mathrm{N}$ of the DM density with respect to the Newtonian $r^{-7/3}$ spike, as a function of $x = r/r_S$, for the adiabatic spike, $\mathcal{G}(x)$ (blue), and for the mound produced by the Oppenheimer-Snyder collapse of a supermassive star, $\mathcal{G}_\mathrm{m}(x)$ (red). Dots show the numerical profiles of Ref.~\cite{Caiozzo:2025mye} for a $10^5\,M_\odot$ BH with compactness $R_\star/r_S = 122.6$, and solid lines the fits of Eqs.~(\ref{eq:gf}) and~(\ref{eq:gmf}). The vertical dash-dotted line marks the radius of the star before collapse, $R_\star$, and the dotted line $\rho = \rho_\mathrm{N}$. }
    \label{fig:fits}
\end{figure}

The relativistic correction can then be defined exactly as before,
\begin{equation}
\begin{aligned}
    \rho_\mathrm{mound}(r) \simeq \rho_\mathrm{N}(r)\;\mathcal G_m\!\left(\frac{r}{r_S};\,\frac{R_\star}{r_S}\right),\\
    \mathcal G_m\left(\frac{r}{r_S};\,\frac{R_\star}{r_S}\right) \equiv \frac{\mathcal M\left({r}/{r_S};\,{R_\star}/{r_S}\right)}{C\,x^{-7/3}}\,.
\end{aligned}
\end{equation}
If we assume the same compactness for each IMBH at formation, $\mathcal G_\mathrm{m}$ is then sufficient to describe the mounds around the entire population of IMBHs. 

We obtain numerical results for both the spike and mound rescaling functions using the profiles for the spike and mound profiles computed in~\cite{Caiozzo:2025mye} for an IMBH of $10^5\,M_\odot$ and compactness $R_\star/r_S = 122.6$. This corresponds to a supermassive star of uniform density $1~\mathrm{g\,cm^{-3}}$, motivated by the accreting-supermassive-star models of Ref.~\cite{Hosokawa:2013mba}, which becomes unstable to general-relativistic collapse at $\sim10^5\,M_\odot$~\cite{Hosokawa:2013mba,Chon_2018,Umeda:2016smj}.

The numerical results are well described by
\begin{equation}
   \mathcal{G}(x) = \left(1-\frac{2}{x}\right)^{1.786}\left(1+\left(\frac{9.447}{x}\right)^{1.347}\right)^{-0.423},
   \label{eq:gf}
\end{equation}
and
\begin{equation}
\begin{aligned}
    \mathcal{G}_{\rm m}(x) = {}&\left(1-\frac{2}{x}\right)^{0.940}\left[1+\left(\frac{53.73}{x}\right)^{2.697}\right]^{-0.412}\\
    &\times\left[1+0.123\,\exp\!\left(-\frac{\ln^2(x/88.55)}{2\times0.544^2}\right)\right].
\end{aligned}
\label{eq:gmf}
\end{equation}
Both fits agree with the numerical profiles to within a percent. The results are shown in Fig.~\ref{fig:fits}.

\bibliographystyle{utcaps_mod} 
\bibliography{bibliography}

@article{KM3NeT:2025npi,
    author = "Aiello, S. and others",
    collaboration = "KM3NeT",
    title = "{Observation of an ultra-high-energy cosmic neutrino with KM3NeT}",
    doi = "10.1038/s41586-024-08543-1",
    journal = "Nature",
    volume = "638",
    number = "8050",
    pages = "376--382",
    year = "2025",
    note = "[Erratum: Nature 640, E3 (2025)]"
}

@BOOK{2019scta.book.....C,
       author = {{Cherenkov Telescope Array Consortium} and {Acharya}, B.~S. and {Agudo}, I. and {Al Samarai}, I. and {Alfaro}, R. and {Alfaro}, J. and {Alispach}, C. and {Alves Batista}, R. and {Amans}, J.-P. and {Amato}, E. and et al.},
        title = "{Science with the Cherenkov Telescope Array}",
         year = 2019,
          doi = {10.1142/10986},
       adsurl = {https://scixplorer.org/abs/2019scta.book.....C}
}

@article{SWGO:2025taj,
    author = "Abreu, P. and others",
    collaboration = "SWGO",
    title = "{Science prospects for the Southern Wide-field Gamma-ray Observatory: SWGO}",
    eprint = "2506.01786",
    archivePrefix = "arXiv",
    primaryClass = "astro-ph.HE",
    doi = "10.1016/j.astropartphys.2026.103313",
    journal = "Astropart. Phys.",
    volume = "185",
    pages = "103313",
    year = "2027"
}

@article{Bird:2015npa,
    author = "Bird, Ralph",
    collaboration = "VERITAS",
    title = "{VERITAS Observations of M31 (the Andromeda Galaxy)}",
    eprint = "1508.07195",
    archivePrefix = "arXiv",
    primaryClass = "astro-ph.HE",
    doi = "10.22323/1.236.0851",
    journal = "PoS",
    volume = "ICRC2015",
    pages = "851",
    year = "2016"
}

@misc{bruel2018fermilatimprovedpass8event,
      title={Fermi-LAT improved Pass~8 event selection}, 
      author={P. Bruel and T. H. Burnett and S. W. Digel and G. Johannesson and N. Omodei and M. Wood},
      year={2018},
      eprint={1810.11394},
      archivePrefix={arXiv},
      primaryClass={astro-ph.IM},
      url={https://arxiv.org/abs/1810.11394}, 
}

@article{VERITAS:2018glk,
    author = "Abeysekara, A. U. and others",
    collaboration = "VERITAS",
    title = "{A Very High Energy $\gamma$-Ray Survey towards the Cygnus Region of the Galaxy}",
    eprint = "1805.05989",
    archivePrefix = "arXiv",
    primaryClass = "astro-ph.HE",
    doi = "10.3847/1538-4357/aac4a2",
    journal = "Astrophys. J.",
    volume = "861",
    number = "2",
    pages = "134",
    year = "2018"
}

@article{HESS:2018pbp,
    author = "Abdalla, H. and others",
    collaboration = "HESS",
    title = "{The H.E.S.S. Galactic plane survey}",
    eprint = "1804.02432",
    archivePrefix = "arXiv",
    primaryClass = "astro-ph.HE",
    doi = "10.1051/0004-6361/201732098",
    journal = "Astron. Astrophys.",
    volume = "612",
    pages = "A1",
    year = "2018"
}

@article{HAWC:2019xhp,
    author = "Abeysekara, A. U. and others",
    collaboration = "HAWC",
    title = "{Measurement of the Crab Nebula at the Highest Energies with HAWC}",
    eprint = "1905.12518",
    archivePrefix = "arXiv",
    primaryClass = "astro-ph.HE",
    doi = "10.3847/1538-4357/ab2f7d",
    journal = "Astrophys. J.",
    volume = "881",
    pages = "134",
    year = "2019"
}

@article{de_Naurois_2009,
   title={A high performance likelihood reconstruction of γ-rays for imaging atmospheric Cherenkov telescopes},
   volume={32},
   ISSN={0927-6505},
   url={http://dx.doi.org/10.1016/j.astropartphys.2009.09.001},
   DOI={10.1016/j.astropartphys.2009.09.001},
   number={5},
   journal={Astroparticle Physics},
   publisher={Elsevier BV},
   author={de Naurois, Mathieu and Rolland, Loïc},
   year={2009},
   month=Dec, pages={231–252} }

@ARTICLE{2019PhRvL.123e1101A,
       author = {{Amenomori}, M. and {Bao}, Y.~W. and {Bi}, X.~J. and {Chen}, D. and {Chen}, T.~L. and {Chen}, W.~Y. and {Chen}, Xu and {Chen}, Y. and {Cirennima} and {Cui}, S.~W. and et al.},
        title = "{First Detection of Photons with Energy beyond 100 TeV from an Astrophysical Source}",
      journal = {\prl},
         year = 2019,
        month = aug,
       volume = {123},
       number = {5},
          eid = {051101},
        pages = {051101},
          doi = {10.1103/PhysRevLett.123.051101},
archivePrefix = {arXiv},
       eprint = {1906.05521},
 primaryClass = {astro-ph.HE},
       adsurl = {https://scixplorer.org/abs/2019PhRvL.123e1101A}
}

@ARTICLE{2020PhRvL.124b1102A,
       author = {{Abeysekara}, A.~U. and {Albert}, A. and {Alfaro}, R. and {Angeles Camacho}, J.~R. and {Arteaga-Vel{\'a}zquez}, J.~C. and {Arunbabu}, K.~P. and {Avila Rojas}, D. and {Ayala Solares}, H.~A. and {Baghmanyan}, V. and {Belmont-Moreno}, E. and et al.},
        title = "{Multiple Galactic Sources with Emission Above 56 TeV Detected by HAWC}",
      journal = {\prl},
         year = 2020,
        month = jan,
       volume = {124},
       number = {2},
          eid = {021102},
        pages = {021102},
          doi = {10.1103/PhysRevLett.124.021102},
archivePrefix = {arXiv},
       eprint = {1909.08609},
 primaryClass = {astro-ph.HE},
       adsurl = {https://scixplorer.org/abs/2020PhRvL.124b1102A}
}

@ARTICLE{2020PhRvL.124m1101A,
       author = {{Albert}, A. and {Alfaro}, R. and {Alvarez}, C. and {Angeles Camacho}, J.~R. and {Arteaga-Vel{\'a}zquez}, J.~C. and {Arunbabu}, K.~P. and {Avila Rojas}, D. and {Ayala Solares}, H.~A. and {Baghmanyan}, V. and {Belmont-Moreno}, E. and et al.},
        title = "{Constraints on Lorentz Invariance Violation from HAWC Observations of Gamma Rays above 100 TeV}",
      journal = {\prl},
         year = 2020,
        month = apr,
       volume = {124},
       number = {13},
          eid = {131101},
        pages = {131101},
          doi = {10.1103/PhysRevLett.124.131101},
archivePrefix = {arXiv},
       eprint = {1911.08070},
 primaryClass = {astro-ph.HE},
       adsurl = {https://scixplorer.org/abs/2020PhRvL.124m1101A}
}

@ARTICLE{2021Natur.594...33C,
       author = {{Cao}, Zhen and {Aharonian}, F.~A. and {An}, Q. and {Axikegu}, L.~X., Bai and {Bai}, Y.~X. and {Bao}, Y.~W. and {Bastieri}, D. and {Bi}, X.~J. and {Bi}, Y.~J. and {Cai}, H. and et al.},
        title = "{Ultrahigh-energy photons up to 1.4 petaelectronvolts from 12 {\ensuremath{\gamma}}-ray Galactic sources}",
      journal = {\nat},
         year = 2021,
        month = jun,
       volume = {594},
       number = {7861},
        pages = {33-36},
          doi = {10.1038/s41586-021-03498-z},
       adsurl = {https://scixplorer.org/abs/2021Natur.594...33C}
}

@article{Vicente:2026dpe,
    author = "Vicente, Rodrigo and Duque, Francisco and Karydas, Theophanes K. and Bertone, Gianfranco",
    title = "{Weighing dark matter particles with gravitational waves}",
    eprint = "2610.37638",
    archivePrefix = "arXiv",
    primaryClass = "gr-qc",
    month = "10",
    year = "2026"
}

@book{Binney2008,
  author    = {Binney, James and Tremaine, Scott},
  title     = {Galactic Dynamics},
  edition   = {2nd},
  year      = {2008},
  publisher = {Princeton University Press},
  address   = {Princeton, NJ},
  isbn      = {9780691130262}
}

@article{Cautun_2020,
   title={The milky way total mass profile as inferred from Gaia DR2},
   volume={494},
   ISSN={1365-2966},
   url={http://dx.doi.org/10.1093/mnras/staa1017},
   DOI={10.1093/mnras/staa1017},
   number={3},
   journal={Monthly Notices of the Royal Astronomical Society},
   publisher={Oxford University Press (OUP)},
   author={Cautun, Marius and Benítez-Llambay, Alejandro and Deason, Alis J and Frenk, Carlos S and Fattahi, Azadeh and Gómez, Facundo A and Grand, Robert J J and Oman, Kyle A and Navarro, Julio F and Simpson, Christine M},
   year={2020},
   month=Apr, pages={4291–4313} }

@article{Bender:2005rq,
    author = "Bender, Ralf and others",
    title = "{Hst stis spectroscopy of the triple nucleus of m31: two nested disks in keplerian rotation around a supermassive black hole}",
    eprint = "astro-ph/0509839",
    archivePrefix = "arXiv",
    doi = "10.1086/432434",
    journal = "Astrophys. J.",
    volume = "631",
    pages = "280",
    year = "2005"
}

@article{Hosokawa:2013mba,
    author = "Hosokawa, Takashi and Yorke, Harold W. and Inayoshi, Kohei and Omukai, Kazuyuki and Yoshida, Naoki",
    title = "{Formation of Primordial Supermassive Stars by Rapid Mass Accretion}",
    eprint = "1308.4457",
    archivePrefix = "arXiv",
    primaryClass = "astro-ph.SR",
    doi = "10.1088/0004-637X/778/2/178",
    journal = "Astrophys. J.",
    volume = "778",
    pages = "178",
    year = "2013"
}

@article{Chon_2018,
   title={Radiation hydrodynamics simulations of the formation of direct-collapse supermassive stellar systems},
   volume={475},
   ISSN={1365-2966},
   url={http://dx.doi.org/10.1093/mnras/sty086},
   DOI={10.1093/mnras/sty086},
   number={3},
   journal={Monthly Notices of the Royal Astronomical Society},
   publisher={Oxford University Press (OUP)},
   author={Chon, Sunmyon and Hosokawa, Takashi and Yoshida, Naoki},
   year={2018},
   month=Jan, pages={4104–4121} }

@article{Umeda:2016smj,
    author = "Umeda, Hideyuki and Hosokawa, Takashi and Omukai, Kazuyuki and Yoshida, Naoki",
    title = "{The Final Fates of Accreting Supermassive Stars}",
    eprint = "1609.04457",
    archivePrefix = "arXiv",
    primaryClass = "astro-ph.SR",
    doi = "10.3847/2041-8205/830/2/L34",
    journal = "Astrophys. J. Lett.",
    volume = "830",
    number = "2",
    pages = "L34",
    year = "2016"
}

@article{Tamm_2012,
   title={Stellar mass map and dark matter distribution in M31},
   volume={546},
   ISSN={1432-0746},
   url={http://dx.doi.org/10.1051/0004-6361/201220065},
   DOI={10.1051/0004-6361/201220065},
   journal={Astronomy \&  Astrophysics},
   publisher={EDP Sciences},
   author={Tamm, A. and Tempel, E. and Tenjes, P. and Tihhonova, O. and Tuvikene, T.},
   year={2012},
   month=Sept, pages={A4} }

@article{GRAVITY:2021xju,
    author = "Abuter, R. and others",
    collaboration = "GRAVITY",
    title = "{Mass distribution in the Galactic Center based on interferometric astrometry of multiple stellar orbits}",
    eprint = "2112.07478",
    archivePrefix = "arXiv",
    primaryClass = "astro-ph.GA",
    doi = "10.1051/0004-6361/202142465",
    journal = "Astron. Astrophys.",
    volume = "657",
    pages = "L12",
    year = "2022"
}

@article{HESS:2016pst,
    author = "Abramowski, A. and others",
    collaboration = "H.E.S.S.",
    title = "{Acceleration of petaelectronvolt protons in the Galactic Centre}",
    eprint = "1603.07730",
    archivePrefix = "arXiv",
    primaryClass = "astro-ph.HE",
    doi = "10.1038/nature17147",
    journal = "Nature",
    volume = "531",
    pages = "476",
    year = "2016"
}

@article{Albert:2024aaa,
    author = "Albert, A. and others",
    title = "{Observation of the Galactic Center PeVatron beyond 100 TeV with HAWC}",
    eprint = "2407.03682",
    archivePrefix = "arXiv",
    primaryClass = "astro-ph.HE",
    doi = "10.3847/2041-8213/ad772e",
    journal = "Astrophys. J. Lett.",
    volume = "973",
    number = "1",
    pages = "L34",
    year = "2024"
}

@article{HAWC:2020hkx,
    author = "Albert, A. and others",
    collaboration = "HAWC",
    title = "{Constraints on the Emission of Gamma-Rays from M31 with HAWC}",
    eprint = "2001.04065",
    archivePrefix = "arXiv",
    primaryClass = "astro-ph.HE",
    doi = "10.3847/1538-4357/ab7999",
    journal = "Astrophys. J.",
    volume = "893",
    number = "1",
    pages = "16",
    year = "2020"
}

@article{Fermi-LAT:2017ztt,
    author = "Ackermann, M. and others",
    collaboration = "Fermi-LAT",
    title = "{Observations of M31 and M33 with the Fermi Large Area Telescope: A Galactic Center Excess in Andromeda?}",
    eprint = "1702.08602",
    archivePrefix = "arXiv",
    primaryClass = "astro-ph.HE",
    doi = "10.3847/1538-4357/aa5c3d",
    journal = "Astrophys. J.",
    volume = "836",
    number = "2",
    pages = "208",
    year = "2017"
}

@article{IceCube:2018ndw,
    author = "Aartsen, M. G. and others",
    collaboration = "IceCube",
    title = "{Search for steady point-like sources in the astrophysical muon neutrino flux with 8 years of IceCube data}",
    eprint = "1811.07979",
    archivePrefix = "arXiv",
    primaryClass = "hep-ph",
    doi = "10.1140/epjc/s10052-019-6680-0",
    journal = "Eur. Phys. J. C",
    volume = "79",
    number = "3",
    pages = "234",
    year = "2019"
}

@article{IceCube:2016tpw,
    author = "Aartsen, M. G. and others",
    collaboration = "IceCube",
    title = "{All-sky Search for Time-integrated Neutrino Emission from Astrophysical Sources with 7 yr of IceCube Data}",
    eprint = "1609.04981",
    archivePrefix = "arXiv",
    primaryClass = "astro-ph.HE",
    doi = "10.3847/1538-4357/835/2/151",
    journal = "Astrophys. J.",
    volume = "835",
    number = "2",
    pages = "151",
    year = "2017"
}

@dataset{Aschersleben2024_catalogue,
  author    = {Aschersleben, Jann and Bertone, Gianfranco and Horns, Dieter and
               Moulin, Emmanuel and Peletier, Reynier and Vecchi, Manuela},
  title     = {Gamma rays from dark matter spikes in {EAGLE} simulations -- {IMBH} mock catalogue},
  version   = {v2},
  publisher = {Zenodo},
  year      = {2024},
  month     = jun,
  doi       = {10.5281/zenodo.11486911},
  url       = {https://doi.org/10.5281/zenodo.11486911}
}

@article{Sandick:2010yd,
    author = "Sandick, Pearl and Diemand, Juerg and Freese, Katherine and Spolyar, Douglas",
    title = "{Black Holes in our Galactic Halo: Compatibility with FGST and PAMELA Data and Constraints on the First Stars}",
    eprint = "1008.3552",
    archivePrefix = "arXiv",
    primaryClass = "astro-ph.CO",
    reportNumber = "UTTG-09-10, TCC-016-10, MCTP-10-30, FERMILAB-PUB-10-319-A-PPD",
    doi = "10.1088/1475-7516/2011/01/018",
    journal = "JCAP",
    volume = "01",
    pages = "018",
    year = "2011"
}

@article{Bertone:2024wbn,
    author = "Bertone, Gianfranco and Wierda, A. Renske A. C. and Gaggero, Daniele and Kavanagh, Bradley J. and Volonteri, Marta and Yoshida, Naoki",
    title = "{Toward a realistic description of dark matter overdensities around black holes}",
    eprint = "2404.08731",
    archivePrefix = "arXiv",
    primaryClass = "astro-ph.CO",
    doi = "10.1103/5nnf-8fz9",
    journal = "Phys. Rev. D",
    volume = "112",
    number = "4",
    pages = "043537",
    year = "2025"
}

@article{Bertone:2006nq,
    author = "Bertone, Gianfranco",
    title = "{Prospects for detecting dark matter with neutrino telescopes in intermediate mass black holes scenarios}",
    eprint = "astro-ph/0603148",
    archivePrefix = "arXiv",
    doi = "10.1103/PhysRevD.73.103519",
    journal = "Phys. Rev. D",
    volume = "73",
    pages = "103519",
    year = "2006"
}

@article{Freese:2022ouh,
    author = "Freese, Katherine and Galstyan, Irina and Sandick, Pearl and Stengel, Patrick",
    title = "{Neutrino point source searches for dark matter spikes}",
    eprint = "2202.01126",
    archivePrefix = "arXiv",
    primaryClass = "astro-ph.CO",
    reportNumber = "NORDITA-2022-002; UTTG-32-2022",
    doi = "10.1088/1475-7516/2022/08/065",
    journal = "JCAP",
    volume = "08",
    pages = "065",
    year = "2022"
}

@article{Kavanagh:2018,
    author = "Kavanagh, Bradley J. and Gaggero, Daniele and Bertone, Gianfranco",
    title = "{Merger rate of a subdominant population of primordial black holes}",
    eprint = "1805.09034",
    archivePrefix = "arXiv",
    primaryClass = "astro-ph.CO",
    doi = "10.1103/PhysRevD.98.023536",
    journal = "Phys. Rev. D",
    volume = "98",
    number = "2",
    pages = "023536",
    year = "2018"
}

@article{Bottaro:2021snn,
    author = "Bottaro, Salvatore and Buttazzo, Dario and Costa, Marco and Franceschini, Roberto and Panci, Paolo and Redigolo, Diego and Vittorio, Ludovico",
    title = "{Closing the window on WIMP Dark Matter}",
    eprint = "2107.09688",
    archivePrefix = "arXiv",
    primaryClass = "hep-ph",
    doi = "10.1140/epjc/s10052-021-09917-9",
    journal = "Eur. Phys. J. C",
    volume = "82",
    number = "1",
    pages = "31",
    year = "2022"
}

@article{Berlin:2016gtr,
    author = "Berlin, Asher and Hooper, Dan and Krnjaic, Gordan",
    title = "{Thermal Dark Matter From A Highly Decoupled Sector}",
    eprint = "1609.02555",
    archivePrefix = "arXiv",
    primaryClass = "hep-ph",
    reportNumber = "FERMILAB-PUB-16-318-A",
    doi = "10.1103/PhysRevD.94.095019",
    journal = "Phys. Rev. D",
    volume = "94",
    number = "9",
    pages = "095019",
    year = "2016"
}

@article{Kim:2019udq,
    author = "Kim, Hyungjin and Kuflik, Eric",
    title = "{Superheavy Thermal Dark Matter}",
    eprint = "1906.00981",
    archivePrefix = "arXiv",
    primaryClass = "hep-ph",
    doi = "10.1103/PhysRevLett.123.191801",
    journal = "Phys. Rev. Lett.",
    volume = "123",
    number = "19",
    pages = "191801",
    year = "2019"
}

@article{Kramer:2020sbb,
    author = "Kramer, Eric David and Kuflik, Eric and Levi, Noam and Outmezguine, Nadav Joseph and Ruderman, Joshua T.",
    title = "{Heavy Thermal Dark Matter from a New Collision Mechanism}",
    eprint = "2003.04900",
    archivePrefix = "arXiv",
    primaryClass = "hep-ph",
    doi = "10.1103/PhysRevLett.126.081802",
    journal = "Phys. Rev. Lett.",
    volume = "126",
    number = "8",
    pages = "081802",
    year = "2021"
}

@article{Frumkin:2022ror,
    author = "Frumkin, Ronny and Kuflik, Eric and Lavie, Itay and Silverwater, Tal",
    title = "{Roadmap to Thermal Dark Matter beyond the Weakly Interacting Dark Matter Unitarity Bound}",
    eprint = "2207.01635",
    archivePrefix = "arXiv",
    primaryClass = "hep-ph",
    doi = "10.1103/PhysRevLett.130.171001",
    journal = "Phys. Rev. Lett.",
    volume = "130",
    number = "17",
    pages = "171001",
    year = "2023"
}

@article{Harigaya:2016nlg,
    author = "Harigaya, Keisuke and Ibe, Masahiro and Kaneta, Kunio and Nakano, Wakutaka and Suzuki, Motoo",
    title = "{Thermal Relic Dark Matter Beyond the Unitarity Limit}",
    eprint = "1606.00159",
    archivePrefix = "arXiv",
    primaryClass = "hep-ph",
    reportNumber = "IPMU16-0071, CTPU-16-14",
    doi = "10.1007/JHEP08(2016)151",
    journal = "JHEP",
    volume = "08",
    pages = "151",
    year = "2016"
}

@article{Geller:2018biy,
    author = "Geller, Michael and Iwamoto, Sho and Lee, Gabriel and Shadmi, Yael and Telem, Ofri",
    title = "{Dark quarkonium formation in the early universe}",
    eprint = "1802.07720",
    archivePrefix = "arXiv",
    primaryClass = "hep-ph",
    doi = "10.1007/JHEP06(2018)135",
    journal = "JHEP",
    volume = "06",
    pages = "135",
    year = "2018"
}

@article{Contino:2018crt,
    author = "Contino, Roberto and Mitridate, Andrea and Podo, Alessandro and Redi, Michele",
    title = "{Gluequark Dark Matter}",
    eprint = "1811.06975",
    archivePrefix = "arXiv",
    primaryClass = "hep-ph",
    doi = "10.1007/JHEP02(2019)187",
    journal = "JHEP",
    volume = "02",
    pages = "187",
    year = "2019"
}

@inproceedings{Wolf:2019hbw,
    author        = "Wolf, Martin",
    title         = "{SkyLLH - A generalized Python-based tool for log-likelihood analyses in multi-messenger astronomy}",
    booktitle     = "36th International Cosmic Ray Conference (ICRC2019)",
    journal       = "PoS",
    volume        = "ICRC2019",
    pages         = "1035",
    year          = "2020",
    doi           = "10.22323/1.358.1035",
    eprint        = "1908.05181",
    archivePrefix = "arXiv",
    primaryClass  = "astro-ph.IM"
}

@misc{merritt2003singlebinaryblackholes,
      title={Single and Binary Black Holes and their Influence on Nuclear Structure}, 
      author={David Merritt},
      year={2003},
      eprint={astro-ph/0301257},
      archivePrefix={arXiv},
      primaryClass={astro-ph},
      url={https://arxiv.org/abs/astro-ph/0301257}, 
}

@misc{herrera2026,
      title={Formation and Redshift Evolution of Dark Matter Spikes}, 
      author={Gonzalo Herrera and Abdelaziz Hussein and Lina Necib and Elliot Y. Davies and Xuejian Shen},
      year={2026},
      eprint={2605.01023},
      archivePrefix={arXiv},
      primaryClass={astro-ph.CO},
      url={https://arxiv.org/abs/2605.01023}, 
}

@article{Karydas:2026ctq,
    author = "Karydas, Theophanes K. and Scarcella, Francesca and Kavanagh, Bradley J. and Bertone, Gianfranco",
    title = "{On the survival of dark matter spikes: Stellar and compact-object perturbations}",
    eprint = "2606.13761",
    archivePrefix = "arXiv",
    primaryClass = "astro-ph.GA",
    month = "6",
    year = "2026"
}

@article{H_berle_2024,
   title={Fast-moving stars around an intermediate-mass black hole in $\omega$ Centauri},
   volume={631},
   ISSN={1476-4687},
   url={http://dx.doi.org/10.1038/s41586-024-07511-z},
   DOI={10.1038/s41586-024-07511-z},
   number={8020},
   journal={Nature},
   publisher={Springer Science and Business Media LLC},
   author={Häberle, Maximilian and others},
   year={2024},
   month=July, pages={285–288} 
}

@article{LIGO:2020,
  author        = {{LIGO Scientific Collaboration} and {Virgo Collaboration}},
  title         = {GW190521: A Binary Black Hole Merger with a Total Mass of $150\,M_{\odot}$},
  journal       = {Physical Review Letters},
  volume        = {125},
  pages         = {101102},
  year          = {2020},
  doi           = {10.1103/PhysRevLett.125.101102},
  eprint        = {2009.01075},
  archivePrefix = {arXiv},
  primaryClass  = {gr-qc}
}

@article{LIGO:2025,
  author        = {{LIGO Scientific Collaboration} and {Virgo Collaboration} and {KAGRA Collaboration}},
  title         = {GW231123: A Binary Black Hole Merger with Total Mass $190$--$265\,M_{\odot}$},
  journal       = {The Astrophysical Journal Letters},
  volume        = {993},
  pages         = {L25},
  year          = {2025},
  doi           = {10.3847/2041-8213/ae0c9c},
  eprint        = {2507.08219},
  archivePrefix = {arXiv},
  primaryClass  = {astro-ph.HE}
}

@article{AmaroSeoane:2017,
  author = {Amaro-Seoane, Pau and others},
  title         = {Laser Interferometer Space Antenna},
  journal       = {arXiv e-prints},
  year          = {2017},
  eprint        = {1702.00786},
  archivePrefix = {arXiv},
  primaryClass  = {astro-ph.IM}
}

@article{LIGOScientific:2021tfm,
    author = "Abbott, Rich and others",
    collaboration = "LIGO Scientific, VIRGO, KAGRA",
    title = "{Search for intermediate-mass black hole binaries in the third observing run of Advanced LIGO and Advanced Virgo}",
    eprint = "2105.15120",
    archivePrefix = "arXiv",
    primaryClass = "astro-ph.HE",
    reportNumber = "LIGO-P2100025",
    doi = "10.1051/0004-6361/202141452",
    journal = "Astron. Astrophys.",
    volume = "659",
    pages = "A84",
    year = "2022"
}

@article{Karlsson2013,
  author        = {Karlsson, Torgny and Bromm, Volker and Bland-Hawthorn, Joss},
  title         = {Pregalactic metal enrichment: The chemical signatures of the first stars},
  journal       = {Reviews of Modern Physics},
  volume        = {85},
  number        = {2},
  pages         = {809--848},
  year          = {2013},
  doi           = {10.1103/RevModPhys.85.809}
}

@article{Greene2020,
  author        = {Greene, Jenny E. and Strader, Jay and Ho, Luis C.},
  title         = {Intermediate-Mass Black Holes},
  journal       = {Annual Review of Astronomy and Astrophysics},
  volume        = {58},
  pages         = {257--312},
  year          = {2020},
  doi           = {10.1146/annurev-astro-032620-021835},
  eprint        = {1911.09678},
  archivePrefix = {arXiv},
  primaryClass  = {astro-ph.GA}
}

@article{Madau2001,
  author        = {Madau, Piero and Rees, Martin J.},
  title         = {Massive Black Holes as Population III Remnants},
  journal       = {The Astrophysical Journal},
  volume        = {551},
  number        = {1},
  pages         = {L27--L30},
  year          = {2001},
  doi           = {10.1086/319848},
  eprint        = {astro-ph/0101223},
  archivePrefix = {arXiv},
  primaryClass  = {astro-ph}
}

@article{Bond1984,
  author        = {Bond, J. Richard and Carr, B. J. and Arnett, W. David},
  title         = {The Evolution of Very Massive Objects},
  journal       = {The Astrophysical Journal},
  volume        = {277},
  pages         = {445--469},
  year          = {1984},
  doi           = {10.1086/161714}
}

@article{Kawaguchi:2008,
  author        = {Kawaguchi, Toshihiro and Kawasaki, Masahiro and Takayama, Tsutomu and Yamaguchi, Masahide and Yokoyama, Jun'ichi},
  title         = {Formation of intermediate-mass black holes as primordial black holes in the inflationary cosmology with running spectral index},
  journal       = {Monthly Notices of the Royal Astronomical Society},
  volume        = {388},
  number        = {3},
  pages         = {1426--1432},
  year          = {2008},
  doi           = {10.1111/j.1365-2966.2008.13523.x},
  eprint        = {0711.3886},
  archivePrefix = {arXiv},
  primaryClass  = {astro-ph}
}

@article{Hawking1971,
  author  = {Hawking, S. W.},
  title   = {Gravitationally Collapsed Objects of Very Low Mass},
  journal = {Monthly Notices of the Royal Astronomical Society},
  volume  = {152},
  number  = {1},
  pages   = {75--78},
  year    = {1971},
  doi     = {10.1093/mnras/152.1.75}
}

@article{Loeb:1994,
    author = "Loeb, Abraham and Rasio, Frederic A.",
    title = "{Collapse of Primordial Gas Clouds and the Formation of Quasar Black Holes}",
    journal = "Astrophys. J.",
    volume = "432",
    pages = "52--66",
    year = "1994",
    doi = "10.1086/174548",
    eprint = "astro-ph/9401026",
    archivePrefix = "arXiv",
    primaryClass = "astro-ph"
}

@article{Lodato:2006,
    author = "Lodato, Giuseppe and Natarajan, Priyamvada",
    title = "{Supermassive black hole formation during the assembly of pre-galactic discs}",
    journal = "Mon. Not. Roy. Astron. Soc.",
    volume = "371",
    number = "4",
    pages = "1813--1823",
    year = "2006",
    doi = "10.1111/j.1365-2966.2006.10801.x",
    eprint = "astro-ph/0606159",
    archivePrefix = "arXiv",
    primaryClass = "astro-ph"
}

@article{Begelman:2006,
    author = "Begelman, Mitchell C. and Volonteri, Marta and Rees, Martin J.",
    title = "{Formation of supermassive black holes by direct collapse in pre-galactic haloes}",
    journal = "Mon. Not. Roy. Astron. Soc.",
    volume = "370",
    number = "1",
    pages = "289--298",
    year = "2006",
    doi = "10.1111/j.1365-2966.2006.10467.x",
    eprint = "astro-ph/0602363",
    archivePrefix = "arXiv",
    primaryClass = "astro-ph"
}

@article{Begelman:1978,
    author = "Begelman, Mitchell C. and Rees, Martin J.",
    title = "{The Fate of Dense Stellar Systems}",
    journal = "Mon. Not. Roy. Astron. Soc.",
    volume = "185",
    number = "4",
    pages = "847--860",
    year = "1978",
    doi = "10.1093/mnras/185.4.847"
}

@article{Quinlan:1990,
    author = "Quinlan, Gerald D. and Shapiro, Stuart L.",
    title = "{The Dynamical Evolution of Dense Star Clusters in Galactic Nuclei}",
    journal = "Astrophys. J.",
    volume = "356",
    number = "2",
    pages = "483--500",
    year = "1990",
    doi = "10.1086/168856"
}

@article{Lee:1993,
    author = "Lee, Myung Hoi",
    title = "{N-Body Evolution of Dense Clusters of Compact Stars}",
    journal = "Astrophys. J.",
    volume = "418",
    pages = "147--162",
    year = "1993"
}

@article{Ebisuzaki:2001,
    author = "Ebisuzaki, Toshikazu and Makino, Junichiro and Tsuru, Takeshi Go and Funato, Yoko and Portegies Zwart, Simon F. and Hut, Piet and McMillan, Stephen L. and Matsushita, Satoki and Matsumoto, Hironori and Kawabe, Ryohei",
    title = "{Missing Link Found? The ``Runaway'' Path to Supermassive Black Holes}",
    journal = "Astrophys. J. Lett.",
    volume = "562",
    pages = "L19--L22",
    year = "2001",
    doi = "10.1086/338118",
    eprint = "astro-ph/0106252",
    archivePrefix = "arXiv",
    primaryClass = "astro-ph"
}

@article{PortegiesZwart:2002,
    author = "Portegies Zwart, Simon F. and McMillan, Stephen L. W.",
    title = "{The Runaway Growth of Intermediate-Mass Black Holes in Dense Star Clusters}",
    journal = "Astrophys. J.",
    volume = "576",
    number = "2",
    pages = "899--907",
    year = "2002",
    doi = "10.1086/341798",
    eprint = "astro-ph/0201055",
    archivePrefix = "arXiv",
    primaryClass = "astro-ph"
}

@article{Miller:2002,
    author = "Miller, M. Coleman and Hamilton, Douglas P.",
    title = "{Production of Intermediate-Mass Black Holes in Globular Clusters}",
    journal = "Mon. Not. Roy. Astron. Soc.",
    volume = "330",
    number = "1",
    pages = "232--240",
    year = "2002",
    doi = "10.1046/j.1365-8711.2002.05112.x",
    eprint = "astro-ph/0106188",
    archivePrefix = "arXiv",
    primaryClass = "astro-ph"
}

@ARTICLE{1995ApJ...440..554Q,
       author = {{Quinlan}, Gerald D. and {Hernquist}, Lars and {Sigurdsson}, Steinn},
        title = "{Models of Galaxies with Central Black Holes: Adiabatic Growth in Spherical Galaxies}",
      journal = {\apj},
         year = 1995,
        month = feb,
       volume = {440},
        pages = {554},
          doi = {10.1086/175295},
archivePrefix = {arXiv},
       eprint = {astro-ph/9407005},
 primaryClass = {astro-ph},
       adsurl = {https://ui.adsabs.harvard.edu/abs/1995ApJ...440..554Q}
}

@article{Eda:2013gg,
    author = "Eda, Kazunari and Itoh, Yousuke and Kuroyanagi, Sachiko and Silk, Joseph",
    title = "{New Probe of Dark-Matter Properties: Gravitational Waves from an Intermediate-Mass Black Hole Embedded in a Dark-Matter Minispike}",
    eprint = "1301.5971",
    archivePrefix = "arXiv",
    primaryClass = "gr-qc",
    doi = "10.1103/PhysRevLett.110.221101",
    journal = "Phys. Rev. Lett.",
    volume = "110",
    number = "22",
    pages = "221101",
    year = "2013"
}

@article{Eda:2014kra,
    author = "Eda, Kazunari and Itoh, Yousuke and Kuroyanagi, Sachiko and Silk, Joseph",
    title = "{Gravitational waves as a probe of dark matter minispikes}",
    eprint = "1408.3534",
    archivePrefix = "arXiv",
    primaryClass = "gr-qc",
    doi = "10.1103/PhysRevD.91.044045",
    journal = "Phys. Rev. D",
    volume = "91",
    number = "4",
    pages = "044045",
    year = "2015"
}

@article{Macedo:2013qea,
    author = "Macedo, Caio F. B. and Pani, Paolo and Cardoso, Vitor and Crispino, Lu{\'\i}s C. B.",
    title = "{Into the lair: gravitational-wave signatures of dark matter}",
    eprint = "1302.2646",
    archivePrefix = "arXiv",
    primaryClass = "gr-qc",
    doi = "10.1088/0004-637X/774/1/48",
    journal = "Astrophys. J.",
    volume = "774",
    pages = "48",
    year = "2013"
}

@article{Barausse:2014tra,
    author = "Barausse, Enrico and Cardoso, Vitor and Pani, Paolo",
    title = "{Can environmental effects spoil precision gravitational-wave astrophysics?}",
    eprint = "1404.7149",
    archivePrefix = "arXiv",
    primaryClass = "gr-qc",
    doi = "10.1103/PhysRevD.89.104059",
    journal = "Phys. Rev. D",
    volume = "89",
    number = "10",
    pages = "104059",
    year = "2014"
}

@article{Karydas:2024fcn,
    author = "Karydas, Theophanes K. and Kavanagh, Bradley J. and Bertone, Gianfranco",
    title = "{Sharpening the dark matter signature in gravitational waveforms.~I.~Accretion and eccentricity evolution}",
    eprint = "2402.13053",
    archivePrefix = "arXiv",
    primaryClass = "gr-qc",
    doi = "10.1103/PhysRevD.111.063070",
    journal = "Phys. Rev. D",
    volume = "111",
    number = "6",
    pages = "063070",
    year = "2025"
}

@article{Kavanagh:2024lgq,
    author = "Kavanagh, Bradley J. and Karydas, Theophanes K. and Bertone, Gianfranco and Di Cintio, Pierfrancesco and Pasquato, Mario",
    title = "{Sharpening the dark matter signature in gravitational waveforms. II. Numerical simulations}",
    eprint = "2402.13762",
    archivePrefix = "arXiv",
    primaryClass = "gr-qc",
    doi = "10.1103/PhysRevD.111.063071",
    journal = "Phys. Rev. D",
    volume = "111",
    number = "6",
    pages = "063071",
    year = "2025"
}

@article{Caiozzo:2025mye,
    author = "Caiozzo, Roberto and Bertone, Gianfranco and Ullio, Piero and Vicente, Rodrigo and Kavanagh, Bradley J. and Gaggero, Daniele",
    title = "{Dark matter mounds from the collapse of supermassive stars: A general-relativistic analysis}",
    eprint = "2512.09985",
    archivePrefix = "arXiv",
    primaryClass = "gr-qc",
    doi = "10.1103/lnhp-tffg",
    journal = "Phys. Rev. D",
    volume = "113",
    number = "6",
    pages = "063052",
    year = "2026"
}

@article{Shapiro:2014oha,
    author = "Shapiro, Stuart L. and Paschalidis, Vasileios",
    title = "{Self-interacting dark matter cusps around massive black holes}",
    eprint = "1402.0005",
    archivePrefix = "arXiv",
    primaryClass = "astro-ph.CO",
    doi = "10.1103/PhysRevD.89.023506",
    journal = "Phys. Rev. D",
    volume = "89",
    number = "2",
    pages = "023506",
    year = "2014"
}

@article{Shapiro:2018vju,
    author = "Shapiro, Stuart L.",
    title = "{Star clusters, self-interacting dark matter halos, and black hole cusps: The fluid conduction model and its extension to general relativity}",
    eprint = "1809.02618",
    archivePrefix = "arXiv",
    primaryClass = "astro-ph.HE",
    doi = "10.1103/PhysRevD.98.023021",
    journal = "Phys. Rev. D",
    volume = "98",
    number = "2",
    pages = "023021",
    year = "2018"
}

@article{Alonso-Alvarez:2024gdz,
    author = "Alonso-{\'A}lvarez, Gonzalo and Cline, James M. and Dewar, Caitlyn",
    title = "{Self-Interacting Dark Matter Solves the Final Parsec Problem of Supermassive Black Hole Mergers}",
    eprint = "2401.14450",
    archivePrefix = "arXiv",
    primaryClass = "astro-ph.CO",
    reportNumber = "CERN-TH-2024-016",
    doi = "10.1103/PhysRevLett.133.021401",
    journal = "Phys. Rev. Lett.",
    volume = "133",
    number = "2",
    pages = "021401",
    year = "2024"
}

@article{VMSabarish:2025tya,
    author = {Sabarish, V. M. and Br{\"u}ggen, Marcus and Schmidt-Hoberg, Kai and Fischer, Moritz S.},
    title = "{Accretion of self-interacting dark matter onto supermassive black holes}",
    eprint = "2505.14779",
    archivePrefix = "arXiv",
    primaryClass = "astro-ph.CO",
    doi = "10.1051/0004-6361/202555586",
    journal = "Astron. Astrophys.",
    volume = "703",
    pages = "A142",
    year = "2025"
}

@article{BetancourtKamenetskaia:2025ivl,
    author = "Betancourt Kamenetskaia, Boris and Fujiwara, Motoko and Ibarra, Alejandro and Toma, Takashi",
    title = "{Dark matter spikes with strongly self-interacting particles}",
    eprint = "2506.12642",
    archivePrefix = "arXiv",
    primaryClass = "hep-ph",
    doi = "10.1088/1475-7516/2025/09/074",
    journal = "JCAP",
    volume = "09",
    pages = "074",
    year = "2025"
}

@article{Wang:2021jic,
    author = "Wang, Jin-Wei and Granelli, Alessandro and Ullio, Piero",
    title = "{Direct Detection Constraints on Blazar-Boosted Dark Matter}",
    eprint = "2111.13644",
    archivePrefix = "arXiv",
    primaryClass = "astro-ph.HE",
    doi = "10.1103/PhysRevLett.128.221104",
    journal = "Phys. Rev. Lett.",
    volume = "128",
    number = "22",
    pages = "221104",
    year = "2022"
}

@article{Granelli:2022ysi,
    author = "Granelli, Alessandro and Ullio, Piero and Wang, Jin-Wei",
    title = "{Blazar-boosted dark matter at Super-Kamiokande}",
    eprint = "2202.07598",
    archivePrefix = "arXiv",
    primaryClass = "astro-ph.HE",
    reportNumber = "SISSA 02/2022/FISI",
    doi = "10.1088/1475-7516/2022/07/013",
    journal = "JCAP",
    volume = "07",
    number = "07",
    pages = "013",
    year = "2022"
}

@article{Cline:2022qld,
    author = "Cline, James M. and Gao, Shan and Guo, Fangyi and Lin, Zhongan and Liu, Shiyan and Puel, Matteo and Todd, Phillip and Xiao, Tianzhuo",
    title = "{Blazar Constraints on Neutrino-Dark Matter Scattering}",
    eprint = "2209.02713",
    archivePrefix = "arXiv",
    primaryClass = "hep-ph",
    doi = "10.1103/PhysRevLett.130.091402",
    journal = "Phys. Rev. Lett.",
    volume = "130",
    number = "9",
    pages = "091402",
    year = "2023"
}

@article{Ferrer:2022kei,
    author = "Ferrer, Francesc and Herrera, Gonzalo and Ibarra, Alejandro",
    title = "{New constraints on the dark matter-neutrino and dark matter-photon scattering cross sections from TXS 0506+056}",
    eprint = "2209.06339",
    archivePrefix = "arXiv",
    primaryClass = "hep-ph",
    reportNumber = "TUM-HEP 1418/22",
    doi = "10.1088/1475-7516/2023/05/057",
    journal = "JCAP",
    volume = "05",
    pages = "057",
    year = "2023"
}

@article{Herrera:2023nww,
    author = "Herrera, Gonzalo and Murase, Kohta",
    title = "{Probing light dark matter through cosmic-ray cooling in active galactic nuclei}",
    eprint = "2307.09460",
    archivePrefix = "arXiv",
    primaryClass = "hep-ph",
    doi = "10.1103/PhysRevD.110.L011701",
    journal = "Phys. Rev. D",
    volume = "110",
    number = "1",
    pages = "L011701",
    year = "2024"
}

@article{DeMarchi:2024riu,
    author = "De Marchi, Andrea Giovanni and Granelli, Alessandro and Nava, Jacopo and Sala, Filippo",
    title = "{Did IceCube discover dark matter around blazars?}",
    eprint = "2412.07861",
    archivePrefix = "arXiv",
    primaryClass = "astro-ph.HE",
    doi = "10.1103/lwqt-p598",
    journal = "Phys. Rev. D",
    volume = "112",
    number = "4",
    pages = "043042",
    year = "2025"
}

@article{Jeesun:2025gzt,
    author = "Jeesun, Sk",
    title = "{Blazar boosted ALP and vector portal dark matter confronting light mediator searches}",
    eprint = "2501.11569",
    archivePrefix = "arXiv",
    primaryClass = "hep-ph",
    doi = "10.1103/PhysRevD.111.103022",
    journal = "Phys. Rev. D",
    volume = "111",
    number = "10",
    pages = "103022",
    year = "2025"
}

@article{Bertone:2002je,
    author = "Bertone, Gianfranco and Sigl, Guenter and Silk, Joseph",
    title = "{Annihilation radiation from a dark matter spike at the galactic center}",
    eprint = "astro-ph/0203488",
    archivePrefix = "arXiv",
    doi = "10.1046/j.1365-8711.2002.05892.x",
    journal = "Mon. Not. Roy. Astron. Soc.",
    volume = "337",
    pages = "98",
    year = "2002"
}

@article{Gnedin:2003rj,
    author = "Gnedin, Oleg Y. and Primack, Joel R.",
    title = "{Dark Matter Profile in the Galactic Center}",
    eprint = "astro-ph/0308385",
    archivePrefix = "arXiv",
    doi = "10.1103/PhysRevLett.93.061302",
    journal = "Phys. Rev. Lett.",
    volume = "93",
    pages = "061302",
    year = "2004"
}

@article{Merritt:2002vj,
    author = "Merritt, David and Milosavljevic, Milos and Verde, Licia and Jimenez, Raul",
    title = "{Dark matter spikes and annihilation radiation from the galactic center}",
    eprint = "astro-ph/0201376",
    archivePrefix = "arXiv",
    reportNumber = "RUTGERS-AP-337",
    doi = "10.1103/PhysRevLett.88.191301",
    journal = "Phys. Rev. Lett.",
    volume = "88",
    pages = "191301",
    year = "2002"
}

@article{Bertone:2005hw,
    author = "Bertone, Gianfranco and Merritt, David",
    title = "{Time-dependent models for dark matter at the Galactic Center}",
    eprint = "astro-ph/0501555",
    archivePrefix = "arXiv",
    reportNumber = "FERMILAB-PUB-05-013-A",
    doi = "10.1103/PhysRevD.72.103502",
    journal = "Phys. Rev. D",
    volume = "72",
    pages = "103502",
    year = "2005"
}

@article{Zhao:2005zr,
    author = "Zhao, Hong-Sheng and Silk, Joseph",
    title = "{Mini-dark halos with intermediate mass black holes}",
    eprint = "astro-ph/0501625",
    archivePrefix = "arXiv",
    doi = "10.1103/PhysRevLett.95.011301",
    journal = "Phys. Rev. Lett.",
    volume = "95",
    pages = "011301",
    year = "2005"
}

@article{Bertone:2005xz,
    author = "Bertone, Gianfranco and Zentner, Andrew R. and Silk, Joseph",
    title = "{A new signature of dark matter annihilations: gamma-rays from intermediate-mass black holes}",
    eprint = "astro-ph/0509565",
    archivePrefix = "arXiv",
    reportNumber = "FERMILAB-PUB-05-408-A",
    doi = "10.1103/PhysRevD.72.103517",
    journal = "Phys. Rev. D",
    volume = "72",
    pages = "103517",
    year = "2005"
}

@article{Bertone:2009kj,
    author = "Bertone, Gianfranco and Fornasa, Mattia and Taoso, Marco and Zentner, AndrewR.",
    title = "{Dark Matter Annihilation around Intermediate Mass Black Holes: an update}",
    eprint = "0905.4736",
    archivePrefix = "arXiv",
    primaryClass = "astro-ph.HE",
    doi = "10.1088/1367-2630/11/10/105016",
    journal = "New J. Phys.",
    volume = "11",
    pages = "105016",
    year = "2009"
}

@article{Bringmann:2009ip,
    author = "Bringmann, Torsten and Lavalle, Julien and Salati, Pierre",
    title = "{Intermediate Mass Black Holes and Nearby Dark Matter Point Sources: A Myth-Buster}",
    eprint = "0902.3665",
    archivePrefix = "arXiv",
    primaryClass = "astro-ph.CO",
    doi = "10.1103/PhysRevLett.103.161301",
    journal = "Phys. Rev. Lett.",
    volume = "103",
    pages = "161301",
    year = "2009"
}

@article{Sandick:2016zeg,
    author = "Sandick, Pearl and Sinha, Kuver and Yamamoto, Takahiro",
    title = "{Black Holes, Dark Matter Spikes, and Constraints on Simplified Models with $t$-Channel Mediators}",
    eprint = "1701.00067",
    archivePrefix = "arXiv",
    primaryClass = "hep-ph",
    doi = "10.1103/PhysRevD.98.035004",
    journal = "Phys. Rev. D",
    volume = "98",
    number = "3",
    pages = "035004",
    year = "2018"
}

@article{Balaji:2023hmy,
    author = "Balaji, Shyam and Sachdeva, Divya and Sala, Filippo and Silk, Joseph",
    title = "{Dark matter spikes around Sgr A* in {\ensuremath{\gamma}}-rays}",
    eprint = "2303.12107",
    archivePrefix = "arXiv",
    primaryClass = "hep-ph",
    doi = "10.1088/1475-7516/2023/08/063",
    journal = "JCAP",
    volume = "08",
    pages = "063",
    year = "2023"
}

@article{Ullio:2001fb,
    author = "Ullio, Piero and Zhao, HongSheng and Kamionkowski, Marc",
    title = "{A Dark matter spike at the galactic center?}",
    eprint = "astro-ph/0101481",
    archivePrefix = "arXiv",
    doi = "10.1103/PhysRevD.64.043504",
    journal = "Phys. Rev. D",
    volume = "64",
    pages = "043504",
    year = "2001"
}

@article{Goerdt:2008,
  author        = {Goerdt, Tobias and Moore, Ben and Read, J. I. and Stadel, Joachim},
  title         = {{Core Creation in Galaxies and Haloes Via Sinking Massive Objects}},
  journal       = {Astrophys. J.},
  volume        = {725},
  pages         = {1707--1716},
  year          = {2010},
  doi           = {10.1088/0004-637X/725/2/1707},
  eprint        = {0806.1951},
  archivePrefix = {arXiv},
  primaryClass  = {astro-ph}
}

@article{Merritt:2006mt,
    author = "Merritt, David and Harfst, Stefan and Bertone, Gianfranco",
    title = "{Collisionally Regenerated Dark Matter Structures in Galactic Nuclei}",
    eprint = "astro-ph/0610425",
    archivePrefix = "arXiv",
    doi = "10.1103/PhysRevD.75.043517",
    journal = "Phys. Rev. D",
    volume = "75",
    pages = "043517",
    year = "2007"
}

@article{Vecchi:2025qbc,
    author = "Vecchi, Manuela and Aschersleben, Jann and Horns, Dieter and Moulin, Emmanuel",
    collaboration = "H.E.S.S.",
    title = "{Search for dark matter around intermediate mass black holes with the H.E.S.S. experiment}",
    eprint = "2510.03023",
    archivePrefix = "arXiv",
    primaryClass = "astro-ph.HE",
    doi = "10.22323/1.501.0534",
    journal = "PoS",
    volume = "ICRC2025",
    pages = "534",
    year = "2025"
}

@article{Aschersleben:2024xsb,
    author = "Aschersleben, J. and Bertone, G. and Horns, D. and Moulin, E. and Peletier, R. F. and Vecchi, M.",
    title = "{Gamma rays from dark matter spikes in EAGLE simulations}",
    eprint = "2401.14072",
    archivePrefix = "arXiv",
    primaryClass = "astro-ph.HE",
    doi = "10.1088/1475-7516/2024/09/005",
    journal = "JCAP",
    volume = "09",
    pages = "005",
    year = "2024"
}

@article{Bauer:2020jay,
    author = "Bauer, Christian W. and Rodd, Nicholas L. and Webber, Bryan R.",
    title = "{Dark matter spectra from the electroweak to the Planck scale}",
    eprint = "2007.15001",
    archivePrefix = "arXiv",
    primaryClass = "hep-ph",
    doi = "10.1007/JHEP06(2021)121",
    journal = "JHEP",
    volume = "06",
    pages = "121",
    year = "2021"
}

@misc{HDMSpectra,
  howpublished = {\url{https://github.com/nickrodd/HDMSpectra}},
}

@article{Nikishov:1961,
  author       = {Nikishov, A I},
  title        = {ABSORPTION OF HIGH ENERGY PHOTONS IN THE UNIVERSE},
  url          = {https://www.osti.gov/biblio/4836265},
  journal      = {Zhur. Eksptl'. i Teoret. Fiz.},
  volume       = {Vol: 41},
  place        = {Country unknown/Code not available},
  year         = {1961},
  month        = {08}}

@article{Gould:1967zza,
    author = "Gould, Robert J. and Schreder, Gerard P.",
    title = "{Opacity of the Universe to High-Energy Photons}",
    doi = "10.1103/PhysRev.155.1408",
    journal = "Phys. Rev.",
    volume = "155",
    pages = "1408--1411",
    year = "1967"
}

@article{Cheng:1970zb,
    author = "Cheng, Hung and Wu, Tai Tsun",
    title = "{Cross sections for two-pair production at infinite energy}",
    doi = "10.1103/PhysRevD.2.2103",
    journal = "Phys. Rev. D",
    volume = "2",
    pages = "2103--2105",
    year = "1970"
}

@article{Griest:1989wd,
    author = "Griest, Kim and Kamionkowski, Marc",
    title = "{Unitarity Limits on the Mass and Radius of Dark Matter Particles}",
    reportNumber = "CFPA-TH-89-013, FERMILAB-PUB-89-205-A",
    doi = "10.1103/PhysRevLett.64.615",
    journal = "Phys. Rev. Lett.",
    volume = "64",
    pages = "615",
    year = "1990"
}

@article{Smirnov:2019ngs,
    author = "Smirnov, Juri and Beacom, John F.",
    title = "{TeV-Scale Thermal WIMPs: Unitarity and its Consequences}",
    eprint = "1904.11503",
    archivePrefix = "arXiv",
    primaryClass = "hep-ph",
    doi = "10.1103/PhysRevD.100.043029",
    journal = "Phys. Rev. D",
    volume = "100",
    number = "4",
    pages = "043029",
    year = "2019"
}

@article{Bramante:2017obj,
    author = "Bramante, Joseph and Unwin, James",
    title = "{Superheavy Thermal Dark Matter and Primordial Asymmetries}",
    eprint = "1701.05859",
    archivePrefix = "arXiv",
    primaryClass = "hep-ph",
    doi = "10.1007/JHEP02(2017)119",
    journal = "JHEP",
    volume = "02",
    pages = "119",
    year = "2017"
}

@article{Hamdan:2017psw,
    author = "Hamdan, Saleh and Unwin, James",
    title = "{Dark Matter Freeze-out During Matter Domination}",
    eprint = "1710.03758",
    archivePrefix = "arXiv",
    primaryClass = "hep-ph",
    doi = "10.1142/S021773231850181X",
    journal = "Mod. Phys. Lett. A",
    volume = "33",
    number = "29",
    pages = "1850181",
    year = "2018"
}

@article{Cirelli:2018iax,
    author = "Cirelli, Marco and Gouttenoire, Yann and Petraki, Kalliopi and Sala, Filippo",
    title = "{Homeopathic Dark Matter, or how diluted heavy substances produce high energy cosmic rays}",
    eprint = "1811.03608",
    archivePrefix = "arXiv",
    primaryClass = "hep-ph",
    doi = "10.1088/1475-7516/2019/02/014",
    journal = "JCAP",
    volume = "02",
    pages = "014",
    year = "2019"
}

@article{Navarro:1996gj,
    author = "Navarro, Julio F. and Frenk, Carlos S. and White, Simon D. M.",
    title = "{A Universal density profile from hierarchical clustering}",
    eprint = "astro-ph/9611107",
    archivePrefix = "arXiv",
    doi = "10.1086/304888",
    journal = "Astrophys. J.",
    volume = "490",
    pages = "493--508",
    year = "1997"
}

@article{Li:2021qkc,
    author = "Li, Siyang and Riess, Adam G. and Busch, Michael P. and Casertano, Stefano and Macri, Lucas M. and Yuan, Wenlong",
    title = "{A Sub-2{\%} Distance to M31 from Photometrically Homogeneous Near-infrared Cepheid Period{\textendash}Luminosity Relations Measured with the Hubble Space Telescope}",
    eprint = "2107.08029",
    archivePrefix = "arXiv",
    primaryClass = "astro-ph.CO",
    doi = "10.3847/1538-4357/ac1597",
    journal = "Astrophys. J.",
    volume = "920",
    number = "2",
    pages = "84",
    year = "2021"
}

@article{Gondolo:1999ef,
    author = "Gondolo, Paolo and Silk, Joseph",
    title = "{Dark matter annihilation at the galactic center}",
    eprint = "astro-ph/9906391",
    archivePrefix = "arXiv",
    reportNumber = "MPI-PHT-99-10, OUAST-99-9",
    doi = "10.1103/PhysRevLett.83.1719",
    journal = "Phys. Rev. Lett.",
    volume = "83",
    pages = "1719--1722",
    year = "1999"
}

@article{Vasiliev:2007vh,
    author = "Vasiliev, Eugene",
    title = "{Dark matter annihilation near a black hole: Plateau vs. weak cusp}",
    eprint = "0707.3334",
    archivePrefix = "arXiv",
    primaryClass = "astro-ph",
    doi = "10.1103/PhysRevD.76.103532",
    journal = "Phys. Rev. D",
    volume = "76",
    pages = "103532",
    year = "2007"
}

@article{Porter:2021tlr,
    author = "Porter, Troy A. and Johannesson, Gudlaugur and Moskalenko, V. Igor",
    title = "{The GALPROP Cosmic-ray Propagation and Nonthermal Emissions Framework: Release v57}",
    eprint = "2112.12745",
    archivePrefix = "arXiv",
    primaryClass = "astro-ph.HE",
    doi = "10.3847/1538-4365/ac80f6",
    journal = "Astrophys. J. Supp.",
    volume = "262",
    number = "1",
    pages = "30",
    year = "2022"
}

@article{Planck2013XVI,
  author  = {{Planck Collaboration} and Ade, P. A. R. and others},
  title   = {Planck 2013 results. XVI. Cosmological parameters},
  journal = {Astron. Astrophys.},
  volume  = {571},
  pages   = {A16},
  year    = {2014},
  doi     = {10.1051/0004-6361/201321591},
  eprint  = {1303.5076}
}

@ARTICLE{Zhao2003,
       author = {{Zhao}, D.~H. and {Jing}, Y.~P. and {Mo}, H.~J. and {B{\"o}rner}, G.},
        title = "{Mass and Redshift Dependence of Dark Halo Structure}",
      journal = {\apjl},
         year = 2003,
        month = nov,
       volume = {597},
       number = {1},
        pages = {L9-L12},
          doi = {10.1086/379734},
archivePrefix = {arXiv},
       eprint = {astro-ph/0309375},
 primaryClass = {astro-ph},
       adsurl = {https://ui.adsabs.harvard.edu/abs/2003ApJ...597L...9Z}
}

@article{LHAASO:2024upb,
    author = "Cao, Zhen and others",
    collaboration = "LHAASO",
    title = "{Constraints on Ultraheavy Dark Matter Properties from Dwarf Spheroidal Galaxies with LHAASO Observations}",
    eprint = "2406.08698",
    archivePrefix = "arXiv",
    primaryClass = "astro-ph.HE",
    doi = "10.1103/PhysRevLett.133.061001",
    journal = "Phys. Rev. Lett.",
    volume = "133",
    number = "6",
    pages = "061001",
    year = "2024"
}

@article{Aharonian:2020iou,
    author = "Aharonian, F. and others",
    title = "{The observation of the Crab Nebula with LHAASO-KM2A for the performance study}",
    eprint = "2010.06205",
    archivePrefix = "arXiv",
    primaryClass = "astro-ph.HE",
    doi = "10.1088/1674-1137/abd01b",
    journal = "Chin. Phys. C",
    volume = "45",
    number = "2",
    pages = "025002",
    year = "2021"
}

@article{HESS:2008ash,
    author = "Aharonian, F. and others",
    collaboration = "H.E.S.S.",
    title = "{Search for Gamma-rays from Dark Matter annihilations around Intermediate Mass Black Holes with the H.E.S.S. experiment}",
    eprint = "0806.2981",
    archivePrefix = "arXiv",
    primaryClass = "astro-ph",
    doi = "10.1103/PhysRevD.78.072008",
    journal = "Phys. Rev. D",
    volume = "78",
    pages = "072008",
    year = "2008"
}

@article{Merritt:2003qk,
    author = "Merritt, David",
    title = "{Evolution of the dark matter distribution at the galactic center}",
    eprint = "astro-ph/0311594",
    archivePrefix = "arXiv",
    doi = "10.1103/PhysRevLett.92.201304",
    journal = "Phys. Rev. Lett.",
    volume = "92",
    pages = "201304",
    year = "2004"
}

@article{LHAASO:2021zta,
    collaboration = "LHAASO",
    title = "{Performance of LHAASO-WCDA and Observation of Crab Nebula as a Standard Candle}",
    eprint = "2101.03508",
    archivePrefix = "arXiv",
    primaryClass = "astro-ph.IM",
    month = "1",
    year = "2021"
}

@article{Sadeghian:2013laa,
    author = "Sadeghian, Laleh and Ferrer, Francesc and Will, Clifford M.",
    title = "{Dark matter distributions around massive black holes: A general relativistic analysis}",
    eprint = "1305.2619",
    archivePrefix = "arXiv",
    primaryClass = "astro-ph.GA",
    doi = "10.1103/PhysRevD.88.063522",
    journal = "Phys. Rev. D",
    volume = "88",
    number = "6",
    pages = "063522",
    year = "2013"
}

@article{Ferrer:2017xwm,
    author = "Ferrer, Francesc and da Rosa, Augusto Medeiros and Will, Clifford M.",
    title = "{Dark matter spikes in the vicinity of Kerr black holes}",
    eprint = "1707.06302",
    archivePrefix = "arXiv",
    primaryClass = "astro-ph.CO",
    doi = "10.1103/PhysRevD.96.083014",
    journal = "Phys. Rev. D",
    volume = "96",
    number = "8",
    pages = "083014",
    year = "2017"
}

@article{Esteban:2024eli,
    author = "Esteban, Ivan and Gonzalez-Garcia, M. C. and Maltoni, Michele and Martinez-Soler, Ivan and Pinheiro, Jo{\~a}o Paulo and Schwetz, Thomas",
    title = "{NuFit-6.0: updated global analysis of three-flavor neutrino oscillations}",
    eprint = "2410.05380",
    archivePrefix = "arXiv",
    primaryClass = "hep-ph",
    reportNumber = "IFT-UAM/CSIC-24-140, YITP-SB-2024-24, IPPP/24/64, IPPP/24/64, IFT-UAM/CSIC-24-140, YITP-SB-2024-24",
    doi = "10.1007/JHEP12(2024)216",
    journal = "JHEP",
    volume = "12",
    pages = "216",
    year = "2024"
}

@article{ParticleDataGroup:2024cfk,
    author = "Navas, S. and others",
    collaboration = "Particle Data Group",
    title = "{Review of particle physics}",
    doi = "10.1103/PhysRevD.110.030001",
    journal = "Phys. Rev. D",
    volume = "110",
    number = "3",
    pages = "030001",
    year = "2024"
}

@article{Berlin:2016vnh,
    author = "Berlin, Asher and Hooper, Dan and Krnjaic, Gordan",
    title = "{PeV-Scale Dark Matter as a Thermal Relic of a Decoupled Sector}",
    eprint = "1602.08490",
    archivePrefix = "arXiv",
    primaryClass = "hep-ph",
    reportNumber = "FERMILAB-PUB-16-040-A",
    doi = "10.1016/j.physletb.2016.06.037",
    journal = "Phys. Lett. B",
    volume = "760",
    pages = "106--111",
    year = "2016"
}

@article{Bierlich:2022pfr,
    author = "Bierlich, Christian and others",
    title = "{A comprehensive guide to the physics and usage of PYTHIA 8.3}",
    eprint = "2203.11601",
    archivePrefix = "arXiv",
    primaryClass = "hep-ph",
    reportNumber = "LU-TP 22-16, MCNET-22-04, FERMILAB-PUB-22-227-SCD",
    doi = "10.21468/SciPostPhysCodeb.8",
    journal = "SciPost Phys. Codeb.",
    volume = "2022",
    pages = "8",
    year = "2022"
}

@article{Cowan:2010js,
    author = "Cowan, Glen and Cranmer, Kyle and Gross, Eilam and Vitells, Ofer",
    title = "{Asymptotic formulae for likelihood-based tests of new physics}",
    eprint = "1007.1727",
    archivePrefix = "arXiv",
    primaryClass = "physics.data-an",
    doi = "10.1140/epjc/s10052-011-1554-0",
    journal = "Eur. Phys. J. C",
    volume = "71",
    pages = "1554",
    year = "2011",
    note = "[Erratum: Eur.Phys.J.C 73, 2501 (2013)]"
}

@article{Abbasi:2026ehs,
    author = "Abbasi, R. and others",
    title = "{IceCube Second Track Data Release IceTracks-DR2: Data from 2008-2022 for Neutrino Source Searches}",
    eprint = "2605.19040",
    archivePrefix = "arXiv",
    primaryClass = "astro-ph.HE",
    month = "5",
    year = "2026"
}

@article{LZ:2024zvo,
    author = "Aalbers, J. and others",
    collaboration = "LZ",
    title = "{Dark Matter Search Results from 4.2{\,}{\,}Tonne-Years of Exposure of the LUX-ZEPLIN (LZ) Experiment}",
    eprint = "2410.17036",
    archivePrefix = "arXiv",
    primaryClass = "hep-ex",
    reportNumber = "FERMILAB-PUB-24-0796-V",
    doi = "10.1103/4dyc-z8zf",
    journal = "Phys. Rev. Lett.",
    volume = "135",
    number = "1",
    pages = "011802",
    year = "2025"
}

@article{XENON:2023cxc,
    author = "Aprile, E. and others",
    collaboration = "XENON",
    title = "{First Dark Matter Search with Nuclear Recoils from the XENONnT Experiment}",
    eprint = "2303.14729",
    archivePrefix = "arXiv",
    primaryClass = "hep-ex",
    doi = "10.1103/PhysRevLett.131.041003",
    journal = "Phys. Rev. Lett.",
    volume = "131",
    number = "4",
    pages = "041003",
    year = "2023"
}

@article{PandaX:2024qfu,
    author = "Bo, Zihao and others",
    collaboration = "PandaX",
    title = "{Dark Matter Search Results from 1.54{\,}{\,}Tonne{\textperiodcentered}Year Exposure of PandaX-4T}",
    eprint = "2408.00664",
    archivePrefix = "arXiv",
    primaryClass = "hep-ex",
    doi = "10.1103/PhysRevLett.134.011805",
    journal = "Phys. Rev. Lett.",
    volume = "134",
    number = "1",
    pages = "011805",
    year = "2025"
}

@article{LHAASO:2023rpg,
    author = "Cao, Zhen and others",
    collaboration = "LHAASO",
    title = "{The First LHAASO Catalog of Gamma-Ray Sources}",
    eprint = "2305.17030",
    archivePrefix = "arXiv",
    primaryClass = "astro-ph.HE",
    doi = "10.3847/1538-4365/acfd29",
    journal = "Astrophys. J. Suppl.",
    volume = "271",
    number = "1",
    pages = "25",
    year = "2024"
}

@article{IceCube:2013cdw,
    author = "Aartsen, M. G. and others",
    collaboration = "IceCube",
    title = "{First observation of PeV-energy neutrinos with IceCube}",
    eprint = "1304.5356",
    archivePrefix = "arXiv",
    primaryClass = "astro-ph.HE",
    doi = "10.1103/PhysRevLett.111.021103",
    journal = "Phys. Rev. Lett.",
    volume = "111",
    pages = "021103",
    year = "2013"
}

@article{Schaye2015,
  author  = {Schaye, J. and Crain, R. A. and Bower, R. G. and others},
  title   = {The {EAGLE} project: simulating the evolution and assembly of galaxies and their environments},
  journal = {MNRAS}, volume = {446}, pages = {521--554}, year = {2015},
  doi     = {10.1093/mnras/stu2058}, eprint = {1407.7040}
}

@article{Crain2015,
  author  = {Crain, R. A. and Schaye, J. and Bower, R. G. and others},
  title   = {The {EAGLE} simulations of galaxy formation: calibration of subgrid physics and model variations},
  journal = {MNRAS}, volume = {450}, pages = {1937--1961}, year = {2015},
  doi     = {10.1093/mnras/stv725}, eprint = {1501.01311}
}

@article{McAlpine2016,
  author  = {McAlpine, S. and Helly, J. C. and Schaller, M. and others},
  title   = {The {EAGLE} simulations of galaxy formation: Public release of halo and galaxy catalogues},
  journal = {Astronomy and Computing}, volume = {15}, pages = {72--89}, year = {2016},
  doi     = {10.1016/j.ascom.2016.02.004}, eprint = {1510.01320}
}

@misc{EAGLE2017, 
title={The EAGLE simulations of galaxy formation: Public release of particle data}, 
      author={The EAGLE team},
      year={2017},
      eprint={1706.09899},
      archivePrefix={arXiv},
      primaryClass={astro-ph.GA},
      url={https://arxiv.org/abs/1706.09899}, 
}

@article{Qin:2025ymc,
    author = "Qin, Wenzer and Kumar, Soubhik and Natarajan, Priyamvada and Weiner, Neal",
    title = "{Not-Quite-Primordial Black Holes}",
    eprint = "2506.13858",
    archivePrefix = "arXiv",
    primaryClass = "astro-ph.CO",
    doi = "10.1103/zfjm-8fnt",
    journal = "Phys. Rev. Lett.",
    volume = "137",
    number = "11",
    pages = "111004",
    year = "2026"
}

@article{Sharpe:2026nqq,
    author = "Sharpe, Charlie and Ginat, Yonadav Barry and Spieksma, Thomas F. M. and Heger, Alexander and Kocsis, Bence",
    title = "{The Depletion of Collisionless Dark Matter Spikes}",
    eprint = "2603.28866",
    archivePrefix = "arXiv",
    primaryClass = "gr-qc",
    month = "3",
    year = "2026"
}

@article{IceCube:2016zyt,
    author = "Aartsen, M. G. and others",
    collaboration = "IceCube",
    title = "{The IceCube Neutrino Observatory: Instrumentation and Online Systems}",
    eprint = "1612.05093",
    archivePrefix = "arXiv",
    primaryClass = "astro-ph.IM",
    doi = "10.1088/1748-0221/12/03/P03012",
    journal = "JINST",
    volume = "12",
    number = "03",
    pages = "P03012",
    year = "2017",
    note = "[Erratum: JINST 19, E05001 (2024)]"
}

@article{Porter:2017vaa,
    author = "Porter, Troy A. and Johannesson, Gudlaugur and Moskalenko, Igor V.",
    title = "{High-Energy Gamma Rays from the Milky Way: Three-Dimensional Spatial Models for the Cosmic-Ray and Radiation Field Densities in the Interstellar Medium}",
    eprint = "1708.00816",
    archivePrefix = "arXiv",
    primaryClass = "astro-ph.HE",
    doi = "10.3847/1538-4357/aa844d",
    journal = "Astrophys. J.",
    volume = "846",
    number = "1",
    pages = "67",
    year = "2017"
}
\end{document}